\documentclass[aps,prd,reprint,showpacs,superscriptaddress]{revtex4-2}

\usepackage{amsmath}
\usepackage{amssymb}
\usepackage{graphicx}
\usepackage{bm}
\usepackage{hyperref}
\usepackage{xcolor}

\graphicspath{{results/}}

\begin{document}

\title{A Shooting-Type Physics-Informed Neural Network for Quasinormal Modes of Massive Scalar Fields in Schwarzschild Spacetime}

\author{M. B. Cruz}
\affiliation{Universidade Estadual da Para\'iba (UEPB), Centro de Ci\^encias Exatas e Sociais Aplicadas (CCEA), R.\ Alfredo Lustosa Cabral, s/n, Salgadinho, Patos - PB, 58706-550 - Brazil}
\email{messiasdebritocruz@servidor.uepb.edu.br}

\date{\today}

\begin{abstract}
We present a shooting-type physics-informed neural network (PINN) for the fundamental quasinormal mode of a massive scalar field in Schwarzschild spacetime. The eigenfunction is represented separately on the horizon and infinity sides of the effective-potential peak; each branch carries the exact asymptotic factor imposed by its boundary condition, including the mass-dependent wave number $q=\sqrt{\omega^2-\mu^2}$ at spatial infinity, multiplied by a neural-network correction. The complex frequency is a trainable parameter, and the two branches are joined at the peak by a matching condition equivalent to the vanishing of the Wronskian. No term of the loss uses a known frequency; a first-order WKB estimate is used only to initialize the search. A loss-landscape diagnostic shows why a single-domain ansatz cannot select the eigenvalue, whereas the shooting ansatz can for $\ell=1,2$. Benchmarked against Leaver's continued-fraction method for field masses $M\mu\le0.25$, the PINN reproduces the fundamental frequency with a mean relative error, averaged over five random seeds, of $0.16$–$0.86\%$ for $\ell=1$ and $0.06$–$0.09\%$ for $\ell=2$, and it converges from initial guesses displaced by $20\%$. A systematic underestimate of the damping rate, observed with a short optimization budget, is traced mainly to premature termination of the L-BFGS stage; a residual underestimate of $|\mathrm{Im}\,\omega|$ persists for $\ell=1$ at the largest mass. The method fails for $\ell=0$, where the loss has no minimum at the eigenvalue and, at the largest mass, the effective potential has no barrier. It also fails for overtones, where the search returns either the fundamental mode or a spurious root. Within these limits, the PINN recovers the fundamental quasinormal frequencies of a massive scalar field for $\ell=1,2$ using only the effective potential and the boundary conditions, which suggests that the approach may be applied to backgrounds for which no continued-fraction recurrence is available.
\end{abstract}

\maketitle

\section{Introduction}
\label{sec:intro}

Quasinormal modes (QNMs) are the characteristic damped oscillations of a black hole that has been perturbed. They are complex eigenfrequencies of the field equations subject to purely ingoing conditions at the event horizon and purely outgoing conditions at infinity, and they carry the imprint of the background geometry rather than of the initial perturbation \cite{Kokkotas1999,Berti2009,Konoplya2011}. Their importance has increased considerably since the direct detection of gravitational waves from binary black hole mergers \cite{Abbott2016}: the late-time ringdown signal is well described by a superposition of QNMs, which makes black hole spectroscopy a test of general relativity in the strong-field regime \cite{Abbott2016tests}.

Most of the analytic and numerical methods developed for QNMs were built for massless fields. Massive fields, however, are physically well motivated. Ultralight bosons such as axion-like particles may form a ``string axiverse'' probed through black hole physics \cite{Arvanitaki2011}, and ultralight scalars are a candidate for dark matter \cite{Hui2017}; see also Ref. \cite{Brito:2015oca} for a review of massive fields around black holes. A mass term changes the problem qualitatively: the effective potential no longer vanishes at infinity but tends to $\mu^2$, the asymptotic wave number becomes $q=\sqrt{\omega^2-\mu^2}$, the outgoing solution acquires a long-range correction, and the spectrum of quasinormal modes coexists with long-lived quasibound states \cite{Ohashi2004,Konoplya2005}. For the massive scalar field on a Schwarzschild background the QNMs have been computed with several techniques, including Leaver's method and a Hill-determinant approach \cite{SimoneWill1992,Konoplya2005,Alves2025}.

The established methods for QNMs are powerful but come with their own limits. Leaver's continued-fraction method \cite{Leaver1985} is essentially exact and reaches high overtones, but it relies on a Frobenius expansion with a three-term recurrence, and such an expansion is available only for a restricted class of metrics; extensions to discontinuous or otherwise nonstandard potentials remain an active topic \cite{Li2026}. WKB expansions \cite{Schutz1985,Iyer1987,Konoplya2003,Konoplya2019} are very general and cheap, but they are asymptotic in the multipole number and degrade for low $\ell$ and for high overtones; more recent work revisits the problem with the exact WKB method \cite{Miyachi2025}. It is therefore of interest to have a method that depends only on the effective potential and on the boundary conditions, and that can be applied unchanged when neither of the two classical approaches is convenient.

Physics-informed neural networks \cite{Raissi2019,Cuomo2022} are a natural candidate. A neural network represents the unknown function, the differential equation and the boundary conditions enter through the loss function, derivatives are obtained by automatic differentiation, and no mesh is required. Neural-network approaches to QNMs have been explored in several settings. The feed-forward neural-network method of Ref. \cite{Ovgun2021} was applied to massive scalar fields in de~Sitter and five-dimensional anti-de Sitter--Schwarzschild spacetimes; Cornell, Ncube and Harmsen \cite{Cornell2022} computed the fundamental QNMs of asymptotically flat Schwarzschild black holes for massless fields with an eigenvalue-solver PINN \cite{Jin2022}, reaching the accuracy of Leaver's and sixth-order WKB results at a higher computational cost; and Ref. \cite{Haddou2023} used PINNs for near-extremal black holes in dRGT massive gravity, where the potential is of P\"oschl--Teller type and the spectrum is known analytically. Other PINN studies address the Regge--Wheeler and Zerilli equations for gravitational perturbations of Schwarzschild in the time domain \cite{Patel2024}, the Teukolsky equation for Kerr black holes \cite{Luna2023,Pombo2025}, supervised and unsupervised PINNs for the Regge--Wheeler and Teukolsky equations \cite{Cornell2024}, quasinormal modes in modified gravity \cite{Luna2024}, and physics-informed operator learning of Kerr spectra, including overtones up to $n=7$ \cite{Gu2026}. In Ref. \cite{Cornell2022} the loss includes regularization and ``seed'' terms that select the mode, and in Ref. \cite{Haddou2023} the training set includes values of the exact eigenfunction. To our knowledge, however, the massive scalar field in the asymptotically flat Schwarzschild geometry, where the eigenfunctions grow exponentially at both ends and the asymptotic wave number is complex, has not been addressed by a PINN.

In this paper we present a shooting-type PINN for the QNMs of a massive scalar field in Schwarzschild spacetime. The eigenfunction is written separately on the horizon side and on the infinity side of the potential peak, each branch carrying the exact leading asymptotics of its boundary condition and a neural-network correction, and the two branches are joined at the peak by a matching condition equivalent to the vanishing of the Wronskian. The complex frequency is a trainable parameter, and no term of the loss refers to a known value of the frequency: the only external input is a first-order WKB estimate used as the initial value of $\omega$. The results are validated a posteriori against the continued-fraction method. We also show, through a loss-landscape diagnostic, why a straightforward single-domain ansatz cannot select the eigenvalue.

The method is validated for the fundamental mode, $n=0$, and for $\ell=1,2$; it is not reliable for overtones, because the matching condition has other roots (the search falls back on the fundamental mode or on a spurious root) that the present loss cannot discriminate (other constructions have reached overtones when exact frequencies enter the training set \cite{Gu2026}; without such supervision, as here, the loss alone does not select them), and it fails for $\ell=0$. Within its scope, for field masses up to $M\mu=0.25$, the complex frequency agrees with the continued fraction to $0.06$--$0.09\%$ for $\ell=2$ and to $0.16$--$0.86\%$ for $\ell=1$.

The paper is organized as follows. Section \ref{sec:framework} describes the Schwarzschild background, the massive scalar perturbation equation and the boundary conditions that define QNMs and quasibound states. Section \ref{sec:method} presents the PINN: the failure of a single-domain ansatz, the shooting ansatz and its loss, the training procedure, a diagnostic of the loss landscape, and the scope limitation for overtones. Section \ref{sec:results} reports the benchmark against Leaver's method, the error analysis and the role of the optimizer budget, the effect of the frequency error on the ringdown waveform, and the cases where the method fails, and Sec. \ref{sec:conclusion} concludes.

\section{Background Geometry and Scalar Perturbation Equation}
\label{sec:framework}

\subsection{The Schwarzschild Spacetime and Tortoise Coordinate}

We consider a static and spherically symmetric vacuum black hole background described by the Schwarzschild metric. In standard spherical coordinates $(t, r, \theta, \phi)$ and in geometrized units $G = c = 1$, the line element is
\begin{equation}
    ds^2 = -f(r)\,dt^2 + \frac{dr^2}{f(r)} + r^2\left(d\theta^2 + \sin^2\theta\, d\phi^2\right),
\end{equation}
with
\begin{equation}
    f(r) = 1 - \frac{2M}{r},
\end{equation}
where $M$ is the black hole mass and the event horizon is at $r_h = 2M$.

To map the exterior region $r \in (2M, +\infty)$ onto the whole real line, we introduce the tortoise coordinate $r_*$ defined by $dr_*/dr = 1/f(r)$,
\begin{equation}
    r_* = r + 2M \ln\left(\frac{r}{2M} - 1\right).
\end{equation}
So, the horizon is sent to $r_* \to -\infty$ and spatial infinity to $r_* \to +\infty$. In the numerical implementation, the origin of $r_*$ is fixed at the light ring $r=3M$, i.e.\ the calculation uses $r_*-r_*(3M)$ with $r_*(3M)=(3-2\ln2)M\simeq0.807$ for $2M=1$; a constant shift of $r_*$ rescales $\psi$ by a constant and does not change $\omega$ (QNMs), but all values of $r_*$ refer to this origin.

In all numerical parts of this work we use units in which $2M=1$, so that $r_h=1$. In these units the frequency $\omega$ and the field mass $\mu$ are measured in $1/(2M)$, and the dimensionless combinations commonly quoted in the literature are $M\omega=\omega/2$ and $M\mu=\mu/2$.

\subsection{The Massive Scalar Field Equation and Effective Potential}

A minimally coupled test scalar field $\Phi$ of mass $\mu$ obeys the Klein--Gordon equation \cite{Brito:2015oca}
\begin{equation}
    (\Box - \mu^2)\,\Phi = 0
    \;\Longleftrightarrow\;
    \frac{1}{\sqrt{-g}}\,\partial_\nu\!\left(\sqrt{-g}\,g^{\mu\nu}\partial_\mu\Phi\right) - \mu^2\Phi = 0,
\end{equation}
where $g=-r^4\sin^2\theta$ is the determinant of the metric. Using the spherical symmetry we separate variables,
\begin{equation}
    \Phi(t,r,\theta,\phi) = \frac{\psi(r)}{r}\,Y_{\ell m}(\theta,\phi)\,e^{-i\omega t},
\end{equation}
with $Y_{\ell m}$ the spherical harmonics, $\ell=0,1,2,\dots$, and $\omega$ a complex frequency. In terms of the tortoise coordinate the radial equation takes the Schr\"odinger-like form \cite{Regge1957,Ohashi2004}
\begin{equation}
\label{eq:master}
    \frac{d^2\psi}{dr_*^2} + \left[\omega^2 - V_\ell(r)\right]\psi = 0,
\end{equation}
with the effective potential
\begin{equation}
\label{eq:potential}
    V_\ell(r) = f(r)\left[\frac{\ell(\ell+1)}{r^2} + \frac{2M}{r^3} + \mu^2\right].
\end{equation}

\begin{figure}[htbp]
    \centering
    \includegraphics[width=0.9\linewidth]{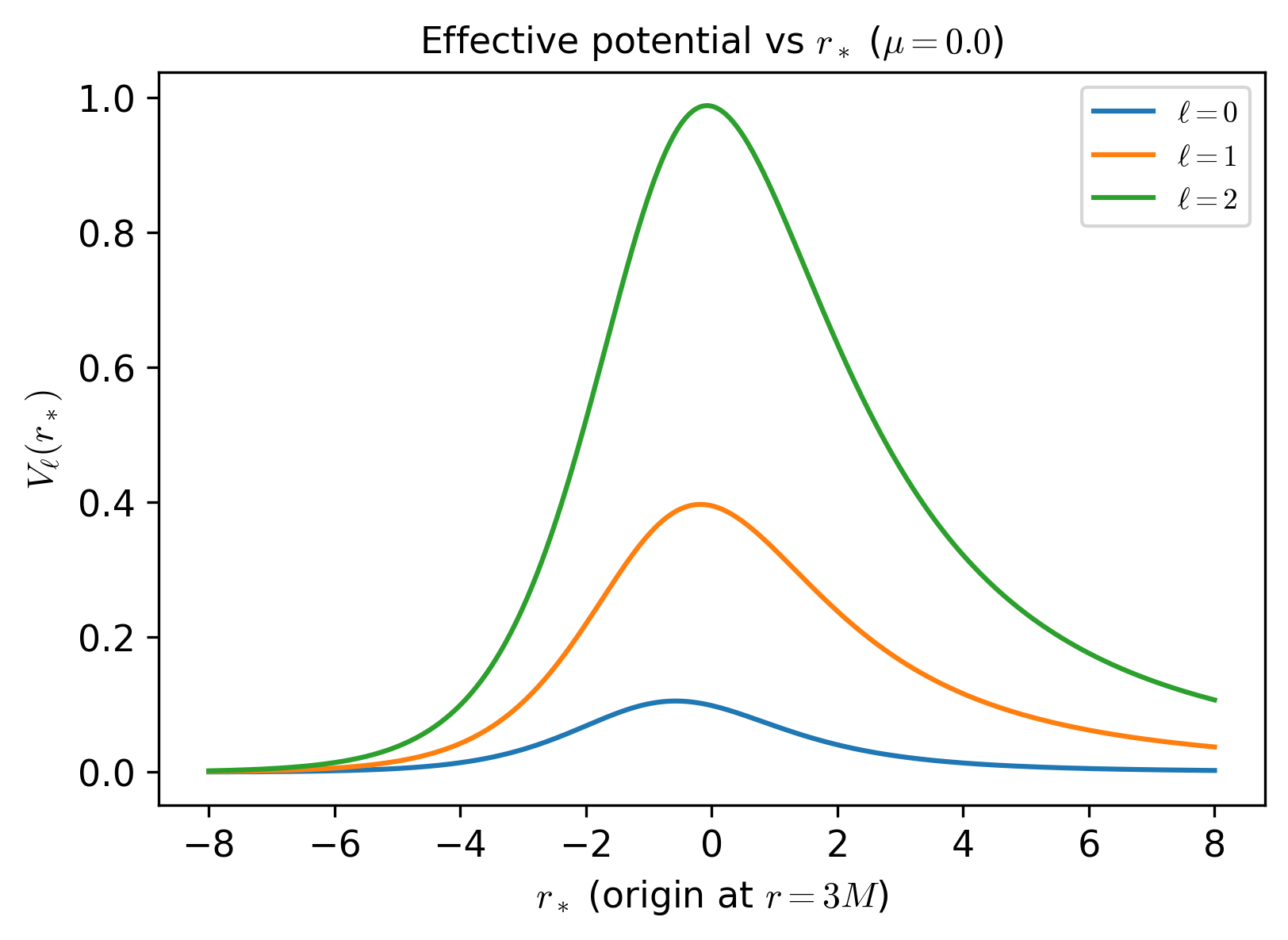}
    \caption{Effective potential $V_\ell(r_*)$ for a massless field ($\mu=0$) and $\ell=0,1,2$ (units $2M=1$; origin of $r_*$ at the light ring $r=3M$).}
    \label{fig:potential_l}
\end{figure}

\begin{figure}[htbp]
    \centering
    \includegraphics[width=0.9\linewidth]{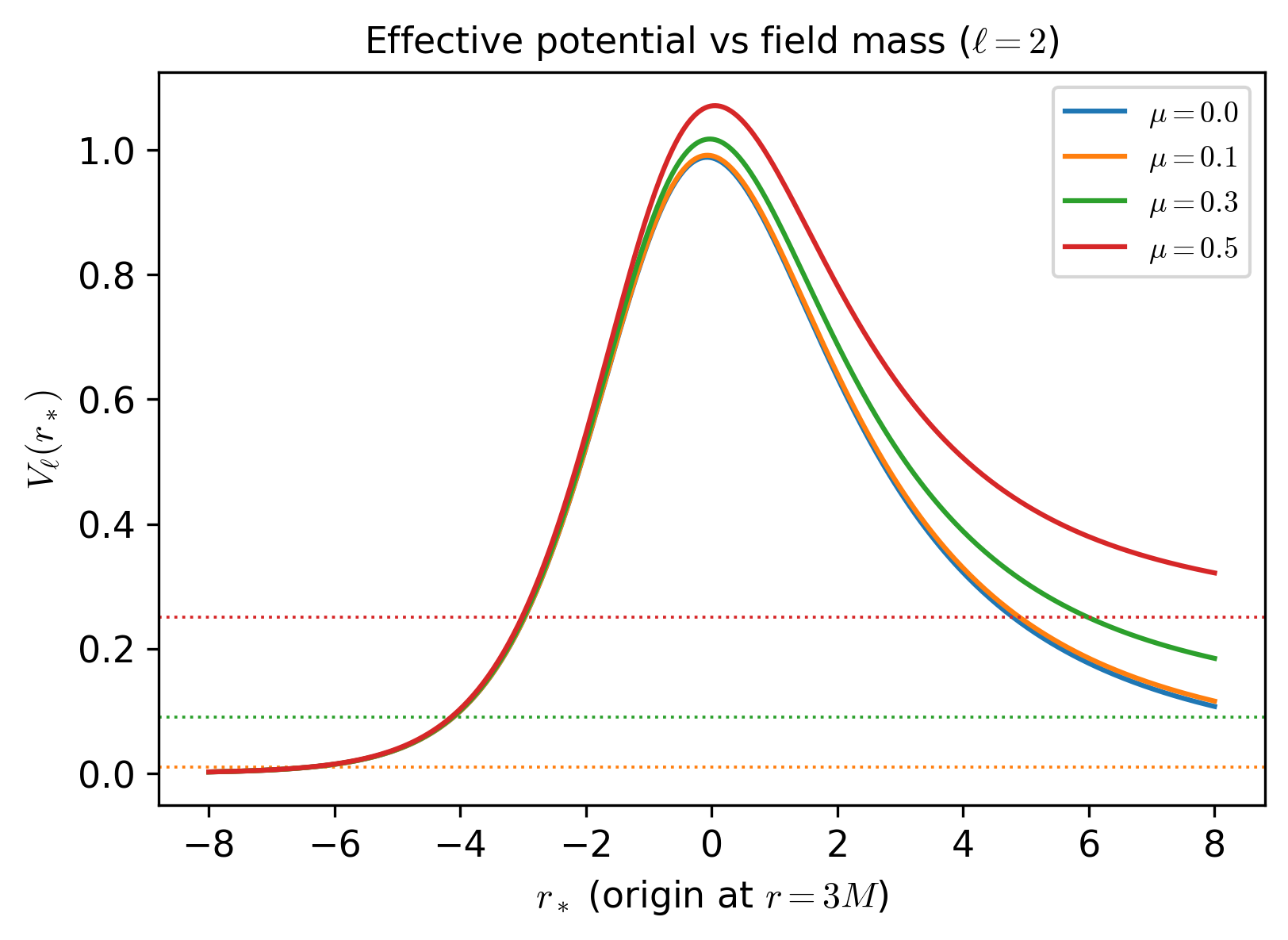}
    \caption{Effective potential $V_\ell(r_*)$ for $\ell=2$ and $\mu=0,\,0.1,\,0.3,\,0.5$ (units $2M=1$). The asymptotic value $\lim_{r_*\to+\infty}V_\ell=\mu^2$ is raised by the field mass. The dotted lines mark the asymptotic values $\mu^2$, which are approached only for $r_*\gg 8$ because of the centrifugal tail.}
    \label{fig:potential_mu}
\end{figure}

The potential of Eq. \eqref{eq:potential} has three ingredients: a centrifugal barrier controlled by $\ell$, a curvature term $2M/r^3$ characteristic of a spin-0 field, and a mass term that raises the asymptotic value of the potential to $V_\ell\to\mu^2$ as $r_*\to+\infty$ (Figs. \ref{fig:potential_l} and \ref{fig:potential_mu}). At the horizon $V_\ell\to0$ exponentially in $r_*$. The potential has a barrier whose maximum is located at $r_*=r_m$; this point plays a central role in our method.

\subsection{Boundary Conditions: Quasinormal Modes and Quasibound States}
\label{sec:framework:bc}

Because of the absorbing horizon and the open boundary at infinity the quasinormal modes are complex, $\omega=\omega_r+i\omega_i$ with $\omega_r,\omega_i\in\mathbb R$. For the time dependence $e^{-i\omega t}$ a damped mode has $\omega_i<0$. The boundary conditions are \cite{Berti2009,Konoplya2011}:
\begin{itemize}
    \item \emph{Horizon} ($r_*\to-\infty$): only ingoing waves, $\psi\sim e^{-i\omega r_*}$.
    \item \emph{Infinity} ($r_*\to+\infty$): the asymptotic solutions are $e^{\pm i q r_*}$, with $q=\sqrt{\omega^2-\mu^2}$. For quasinormal modes one requires the outgoing solution, $\psi\sim e^{+iqr_*}$, up to a slowly varying factor generated by the long-range tail $V_\ell\simeq\mu^2-2M\mu^2/r$ of the potential, $\psi\sim e^{iqr_*}\,r^{iM\mu^2/q}$.
\end{itemize}
We take the principal branch of the square root, $\mathrm{Re}\,q>0$. For $\omega_r>\mu$ and $\omega_i<0$ one has $\mathrm{Im}\,q^2=2\omega_r\omega_i<0$, hence $q_i<0$. Both asymptotic conditions then correspond to eigenfunctions that \emph{grow} exponentially, as $|\psi|\sim e^{|\omega_i||r_*|}$ toward the horizon and $|\psi|\sim e^{|q_i|r_*}$ toward infinity: quasinormal eigenfunctions are not normalizable in the usual sense, and the boundary conditions must be understood through analytic continuation. This is why a numerical method that imposes them by requiring $\psi\to0$ is inappropriate, and why our construction will build the exact exponential factors into the ansatz.

Quasibound states are the other class of solutions of Eq. \eqref{eq:master} with a mass term \cite{Detweiler1980,Dolan2007}. They have $\omega_r<\mu$ and are trapped in the potential well outside the barrier; their eigenfunctions decay at infinity, $\psi\sim e^{-\sqrt{\mu^2-\omega^2}\,r_*}$, which corresponds to the \emph{other} branch of $q$, $q=+i\sqrt{\mu^2-\omega^2}$. On the principal branch used for the QNM boundary condition, a frequency with $\omega_r<\mu$ instead selects an exponentially growing solution at infinity. The two families are therefore distinguished by the branch of $q$, and the regime $\omega_r\approx\mu$ is where the identification of a mode as a QNM or as a quasibound state becomes delicate. This question can be connected with the accuracy of the method for $\ell=0$.

\subsection{Reference Methods}
\label{sec:framework:ref}

Two classical methods enter this work: first-order WKB, used as an initial condition and as a baseline for comparison, and the continued fraction, used as the independent benchmark.

\emph{First-order WKB} \cite{Schutz1985}. Expanding the potential around its maximum, the quasinormal frequencies satisfy
\begin{equation}
\label{eq:wkb}
    \omega^2 = V_0 - i\left(n+\tfrac12\right)\sqrt{-2V_0''},
\end{equation}
where $V_0=V_\ell(r_m)$, $V_0''=d^2V_\ell/dr_*^2\big|_{r_m}$, and $n=0,1,2,\dots$ is the overtone number. The formula is cheap and requires only the potential, but it is an asymptotic result in $\ell$ and is poor for $\ell=0$; higher-order versions, in particular with Pad\'e approximants, improve it \cite{Iyer1987,Konoplya2003,Konoplya2019}. We use Eq. \eqref{eq:wkb} to provide the initial value of $\omega$ for the PINN and as a baseline against which the accuracy of the PINN is compared.

\emph{Continued fraction} \cite{Leaver1985}. For Schwarzschild, a Frobenius-type expansion of the solution that satisfies the boundary conditions leads to a three-term recurrence relation whose coefficients depend on $\omega$, $\ell$ and $\mu$ (the extension of Leaver's method to a massive field is discussed in Ref. \cite{Konoplya2011}); the QNM condition is that the minimal solution of the recurrence exists, which is equivalent to the vanishing of a continued fraction. The $n$-th overtone is the root of the continued fraction inverted $n$ times, which improves the convergence for high $n$. We implement this method with multiple-precision arithmetic and use it only as the reference against which the PINN is compared after training; it never enters the loss and is never used to initialize $\omega$.

\section{Methodology: Shooting-Type Physics-Informed Neural Network}
\label{sec:method}

The problem defined by Eq. \eqref{eq:master} and the boundary conditions of Sec.~\ref{sec:framework:bc} is a non-Hermitian eigenvalue problem in which both the complex frequency $\omega$ and the eigenfunction $\psi(r_*)$ are unknown. In a PINN \cite{Raissi2019,Cuomo2022} the eigenfunction is represented by a neural network, $\omega$ is promoted to a trainable parameter, and the differential equation and boundary conditions enter through the loss; derivatives are obtained by automatic differentiation. The wave equation is linear and homogeneous, so $\psi$ is defined only up to a complex constant, and a normalization condition is needed to exclude the trivial solution $\psi\equiv0$. The complex field is handled through two real network outputs, the real and imaginary parts.

\subsection{Why a single-domain ansatz fails}
\label{sec:method:failure}

A natural first construction represents the whole line with one network $\mathcal N(r_*)=\mathcal N_r+i\mathcal N_i$ multiplied by an analytic prefactor,
\begin{equation}
\label{eq:single}
    \psi(r_*)=\mathcal N(r_*)\,e^{i\omega_r r_*}\,e^{\omega_i|r_*|}.
\end{equation}
The exact asymptotics are $\psi\sim e^{-i\omega r_*}$, with $|\psi|=e^{|\omega_i||r_*|}$, as $r_*\to-\infty$, and $\psi\sim e^{iqr_*}$, with $|\psi|=e^{|q_i|r_*}$, as $r_*\to+\infty$ (for QNMs $\omega_i<0$ and $q_i<0$): the eigenfunctions grow exponentially at both ends and the oscillatory phase has opposite orientation on the two sides. The prefactor in Eq. \eqref{eq:single} has instead the same phase $e^{i\omega_r r_*}$ and a \emph{decaying} envelope on both sides. The network must therefore supply the factors $e^{-2i\omega_r r_*}e^{2|\omega_i||r_*|}$ on the horizon side and a growth $e^{(|q_i|+|\omega_i|)r_*}$ at infinity by itself; the boundary conditions are not built into the ansatz.

\begin{figure}[htbp]
    \centering
    \includegraphics[width=0.9\linewidth]{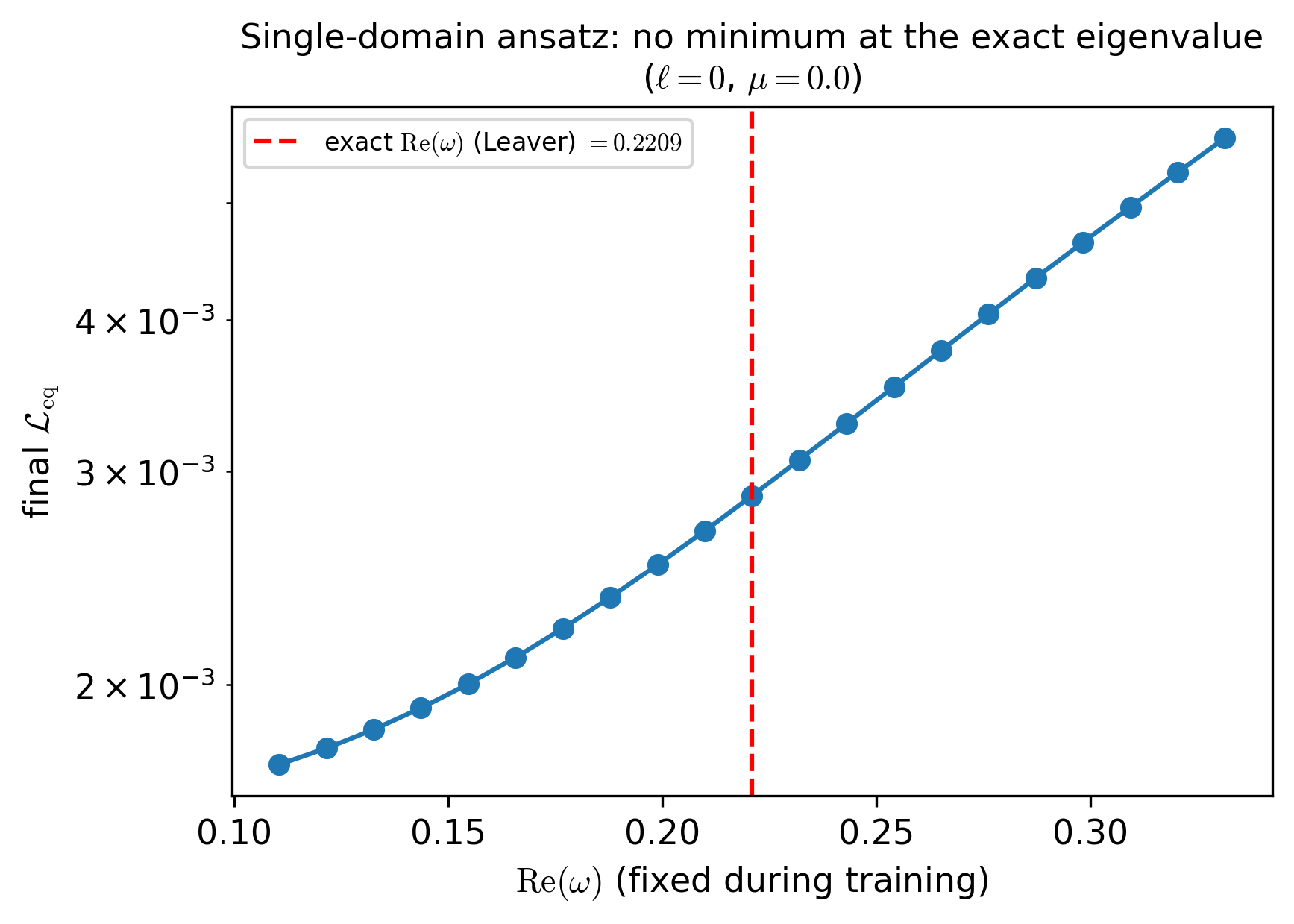}
    \caption{Final differential-equation residual of the single-domain ansatz, Eq. \eqref{eq:single}, as a function of the frozen $\mathrm{Re}\,\omega$ ($\ell=0$, $\mu=0$, $\omega_i$ fixed at its exact value). The dashed line marks the exact $\omega_r$. The loss has no minimum at the eigenvalue.}
    \label{fig:landscape_single}
\end{figure}

More fundamentally, no term of the loss ties the two asymptotic regions together. To test whether the loss can single out the eigenvalue, we fix $\omega_i$ at its exact value (obtained with the continued-fraction method), scan $\omega_r$ between $0.5$ and $1.5$ times its exact value, and for each value train only the network weights (three hidden layers of 32 $\tanh$ units, 400 Adam epochs) on $\mathcal L_{\rm eq}+\mathcal L_{\rm norm}$, for $\ell=0$ and $\mu=0$. Figure \ref{fig:landscape_single} shows that the final residual increases monotonically with $\omega_r$ and has no minimum at the exact eigenvalue. For any $\omega$ the equation admits a two-dimensional space of solutions on the truncated domain, and a flexible network can fit one of them; the residual then measures how hard that fit is, which grows with the oscillation frequency, rather than whether both boundary conditions hold simultaneously. Gradient descent on $(\theta,\omega)$ is thus drawn toward small $\omega_r$ irrespective of the physical spectrum. Any penalty toward a reference frequency would make the benchmark circular, so the final method contains none.

\subsection{Shooting ansatz and matching condition}
\label{sec:method:shooting}

The remedy is the classical shooting strategy, used for Schwarzschild QNMs since the direct-integration work of Chandrasekhar and Detweiler \cite{Chandrasekhar1975}. We split the domain at the point $r_m$ where $V_\ell(r_*)$ is maximal and describe each side with its own ansatz, which carries the exact leading asymptotics of that side:
\begin{align}
    \psi_H(r_*)&=G_H(r_*)\,e^{-i\omega(r_*-r_m)}, & r_*&\le r_m,\\
    \psi_\infty(r_*)&=G_\infty(r_*)\,e^{+iq(r_*-r_m)}, & r_*&\ge r_m, \label{eq:psiinf}
\end{align}
with $q=\sqrt{\omega^2-\mu^2}$ on the principal branch. The ansatz carries only the leading factor $e^{iqr_*}$; the logarithmic phase $r^{iM\mu^2/q}$ of Sec.~\ref{sec:framework:bc} is not built in and must be learned by $G_\infty$. The factors $G_H,G_\infty$ are complex-valued outputs of two independent feed-forward networks (three hidden layers of 32 neurons, $\tanh$ activation, two real outputs each). For $\omega_i<0$ and $q_i<0$ the prefactors grow toward $r_*\to\mp\infty$ exactly as the physical solution does, so $G_H$ and $G_\infty$ are expected to remain smooth and of order one. Both branches obey the same equation $\psi''+(\omega^2-V_\ell)\psi=0$, in which $\omega$ (not $q$) appears; $q$ enters only through the asymptotic prefactor of the infinity branch.

For a given $\omega$, each branch is a solution that satisfies the boundary condition on its own side. They describe a single global quasinormal mode if and only if they join at $r_m$, i.e.\ if the Wronskian vanishes,
\begin{equation}
\label{eq:W}
    W(\omega)=\left[\psi_H\psi_\infty'-\psi_H'\psi_\infty\right]_{r_m}=0,
\end{equation}
which is the quantization condition of the classical shooting method. In the PINN it enters the loss through the normalization and matching terms below. Splitting the complex equation into real and imaginary parts, the residuals on each branch are
\begin{align}
    \mathcal R_r&=\psi_r''+\left[\omega_r^2-\omega_i^2-V_\ell\right]\psi_r-2\omega_r\omega_i\,\psi_i,\\
    \mathcal R_i&=\psi_i''+\left[\omega_r^2-\omega_i^2-V_\ell\right]\psi_i+2\omega_r\omega_i\,\psi_r,
\end{align}
and the total loss is
\begin{equation}
    \mathcal L=\mathcal L_{\rm eq}+\mathcal L_{\rm norm}+\lambda_m\mathcal L_{\rm match}+\mathcal L_{\rm stab},
\end{equation}
with
\begin{align}
    \mathcal L_{\rm eq}&=\frac1{N_H}\sum_{r_*\in\mathcal T_H}\!\left(\mathcal R_r^2+\mathcal R_i^2\right)+\frac1{N_\infty}\sum_{r_*\in\mathcal T_\infty}\!\left(\mathcal R_r^2+\mathcal R_i^2\right),\\
    \mathcal L_{\rm norm}&=\left|\psi_H(r_m)-1\right|^2+\left|\psi_\infty(r_m)-1\right|^2,\\
    \mathcal L_{\rm match}&=\left|\psi_H'(r_m)-\psi_\infty'(r_m)\right|^2,\\
    \mathcal L_{\rm stab}&=\kappa_s\left[\mathrm{ReLU}(\omega_i+\delta)\right]^2.
\end{align}

The complex normalization $\psi_H(r_m)=\psi_\infty(r_m)=1$ removes the trivial solution and fixes the amplitude and phase of each branch at the matching point. With both functions equal to one at $r_m$, the equality of the derivatives is equivalent to $W=0$, Eq. \eqref{eq:W}, exactly. The term $\mathcal L_{\rm stab}$ keeps the search in the damped half-plane ($\delta=0.02$, $\kappa_s=100$), and we use $\lambda_m=5$. The sets $\mathcal T_H$ and $\mathcal T_\infty$ contain $1500$ uniformly spaced points each, on $[-L,r_m]$ and $[r_m,L]$ with $L=8$. \emph{No term of the loss refers to a known value of the frequency.}

\subsection{Initialization and optimization}
\label{sec:method:training}

The only external input is the initial value of $\omega$, given by the first-order WKB formula, Eq. \eqref{eq:wkb}. The potential maximum $r_m$ and the second derivative $V_0''$ are computed by automatic differentiation of the potential, with $r_m$ located by a grid search followed by Newton refinement. This estimate has a complex error of about $4$--$5\%$ for $\ell=2$ and $10$--$12\%$ for $\ell=1$, and is very poor for $\ell=0$; it enters only as an initial condition.

Training uses Adam \cite{Kingma2015} (learning rate $2\times10^{-3}$, 1500 epochs) followed by L-BFGS \cite{Liu1989} (strong-Wolfe line search, learning rate $0.05$, at most 500 iterations). The L-BFGS stage ends through its stopping criteria ($10^{-7}$ on the gradient, $10^{-9}$ on the change of loss), after $100$--$320$ iterations in all runs of the statistical study, within the budget except for one run of $40$, which stopped at the evaluation limit described below. The size of the budget nevertheless matters: with a limit of $100$ iterations, the default limit of PyTorch of $1.25$ times the maximum number of iterations on the number of function evaluations stops the optimizer after only about $62$ iterations, before convergence, and this early stop is the main source of the underestimate of $|\mathrm{Im}\,\omega|$. Both optimizers act jointly on the network weights and on $(\omega_r,\omega_i)$. Computations are done in double precision, with the random seed set explicitly in every run of the statistical study (seeds $0$--$4$); one mode takes about 200\,s (median) on a laptop CPU. The map $r(r_*)$ needed to evaluate the potential is obtained by numerical quadrature of $dr_*/dr$ in double precision, on nodes geometrically spaced in $r-r_h$ so that the logarithmic behavior near the horizon is resolved, followed by cubic interpolation; a regression test compares the resulting potential with the analytic one at representative points in $-8\le r_*\le 8$. The derivative $dr/dr_*$ is supplied analytically in the backward pass, so that the interpolation itself is never differentiated. The method is implemented in PyTorch; the training, the WKB initialization and the diagnostics require only the effective potential, built from a generic static, spherically symmetric metric, so the PINN itself does not depend on the specific background.

\subsection{Does the loss select the eigenvalue?}
\label{sec:method:landscape}

Three properties of the construction should be assessed rather than assumed. (i) The prefactors carry the exact leading asymptotics on each side by design. (ii) The regularity of $G_H$ and $G_\infty$ is not enforced by any loss term: it relies on the smooth $\tanh$ parametrization and on the training schedule, so the matching condition is the exact eigenvalue condition only insofar as $G_H$ and $G_\infty$ remain regular. (iii) The complex normalization makes the matching of derivatives equivalent to $W=0$, but both normalizations are imposed softly through $\mathcal L_{\rm norm}$, so the continuity of $\psi$ at $r_m$ holds only to the extent that this term vanishes; we therefore report a posteriori the mismatch $|\psi_H(r_m)-\psi_\infty(r_m)|$.

\begin{figure*}[htbp]
    \centering
    \includegraphics[width=0.42\linewidth]{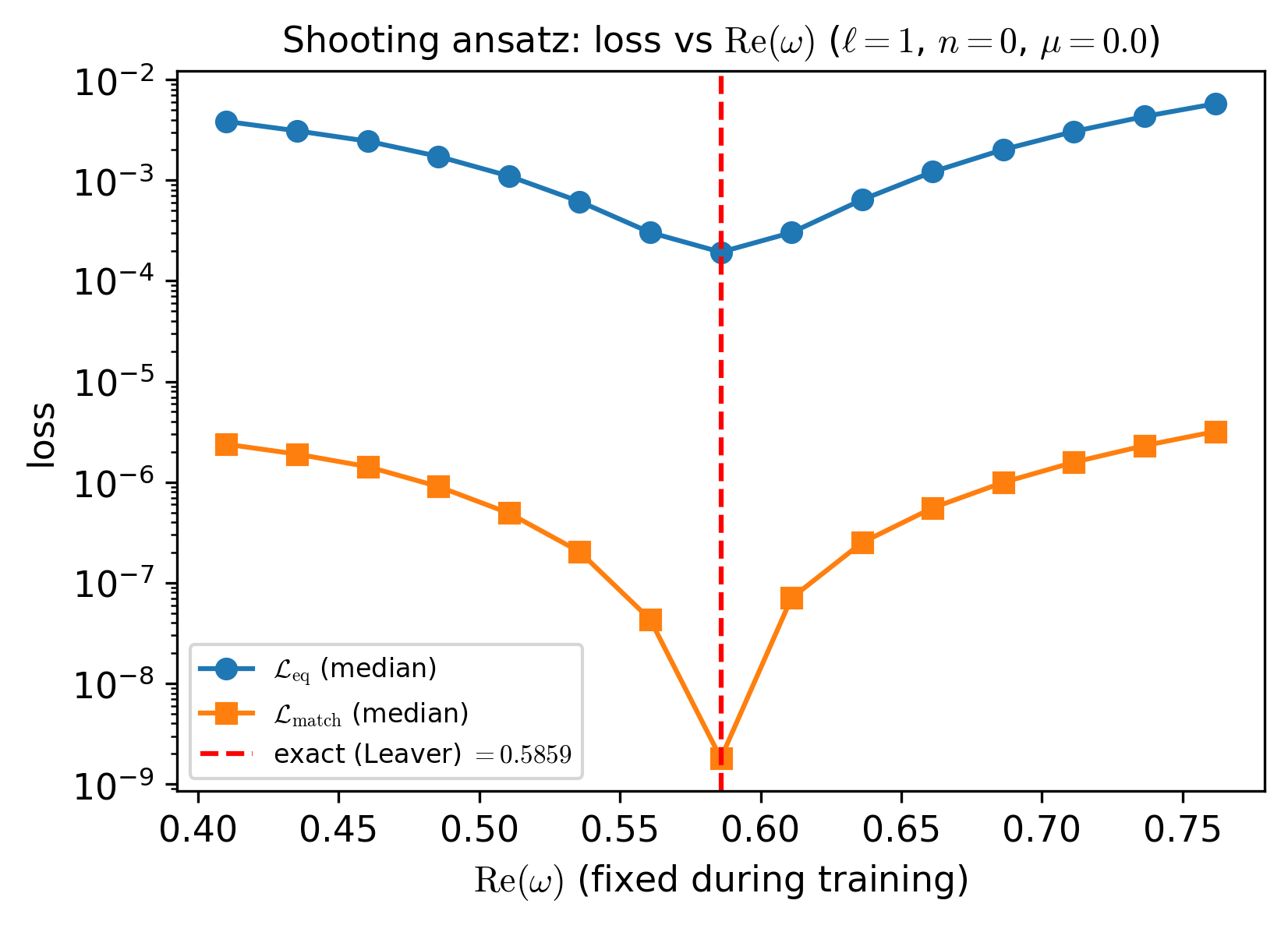}\hfill
    \includegraphics[width=0.42\linewidth]{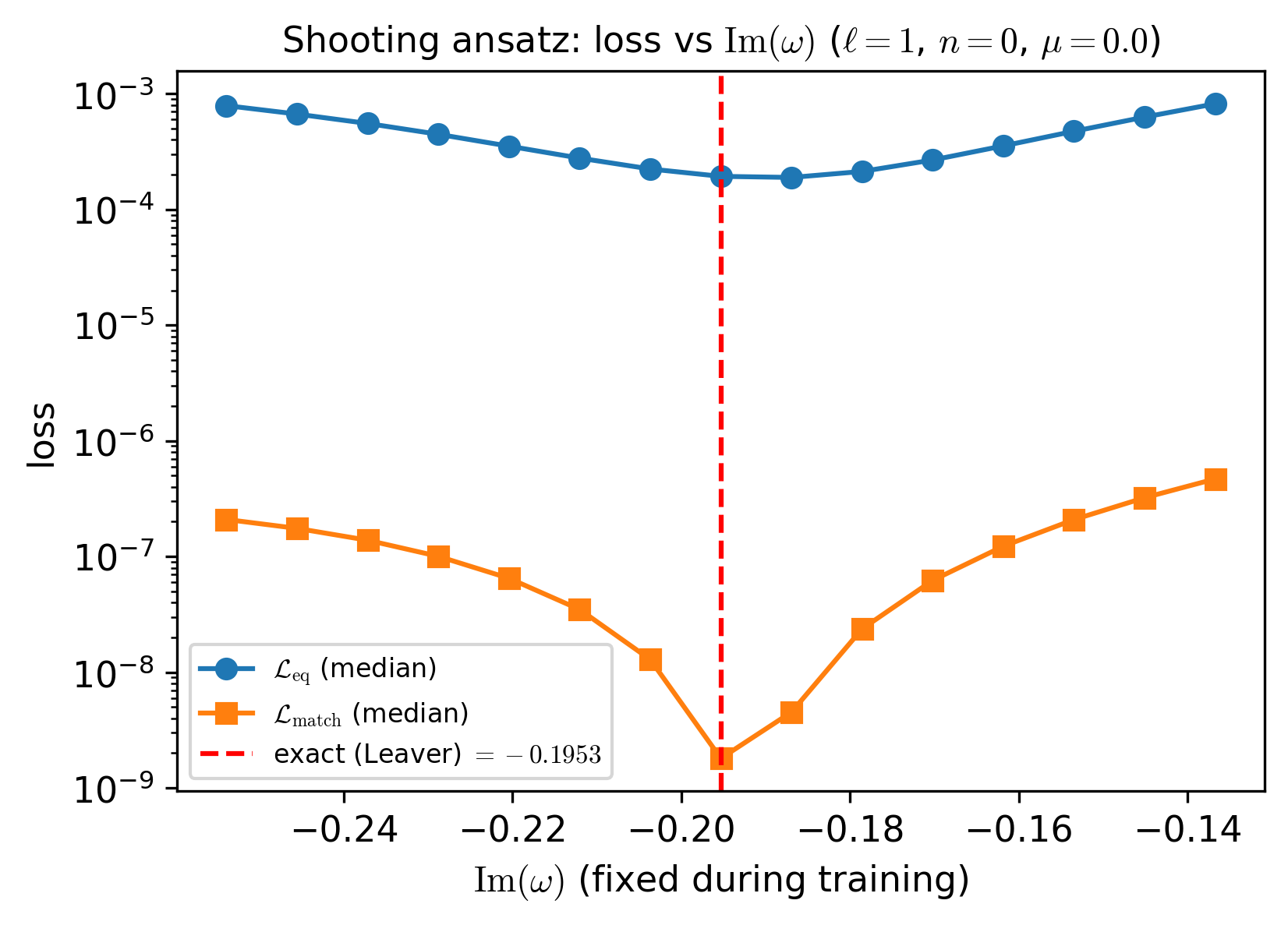}\\[2pt]
    \includegraphics[width=0.42\linewidth]{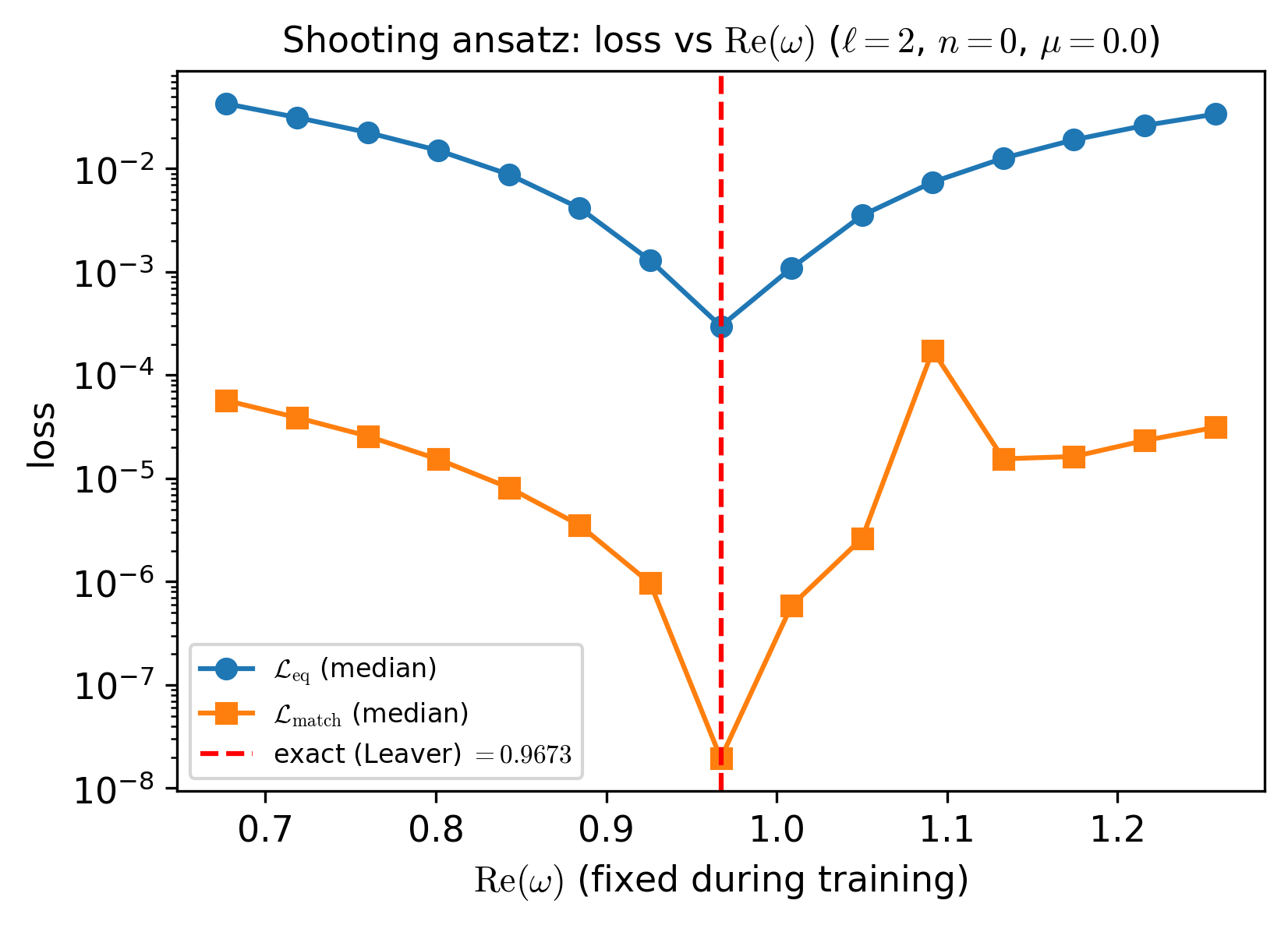}\hfill
    \includegraphics[width=0.42\linewidth]{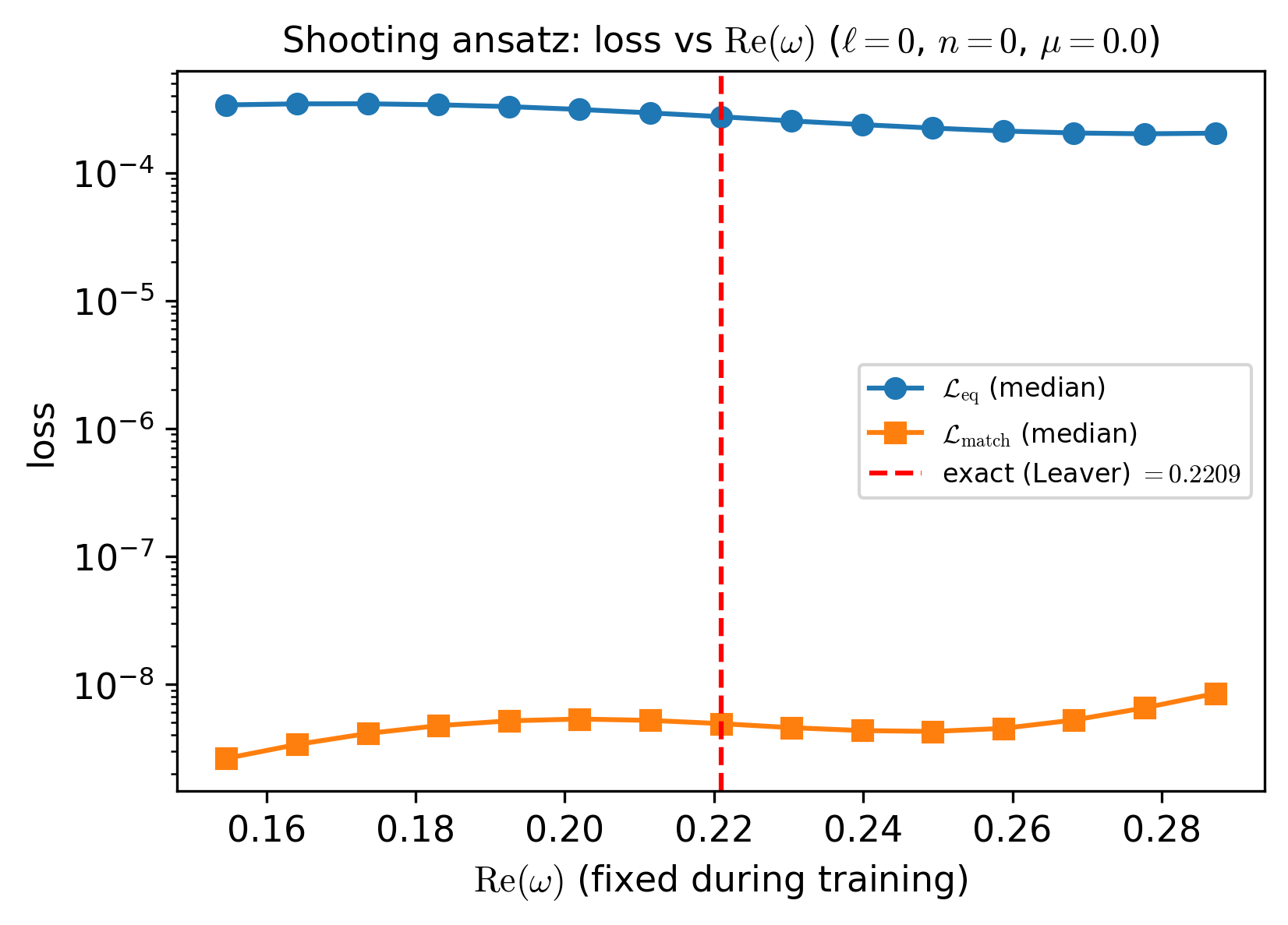}
    \caption{Loss landscape of the shooting ansatz ($\mu=0$). Each panel scans one component of $\omega$ (the other fixed at its exact value), trains only the network weights, and shows the median of $\mathcal L_{\rm eq}$ and $\mathcal L_{\rm match}$ over the last 50 Adam steps. Dashed line: exact value (continued fraction). Top: $\ell=1$, scanning $\mathrm{Re}\,\omega$ (left) and $\mathrm{Im}\,\omega$ (right). Bottom: $\ell=2$ scanning $\mathrm{Re}\,\omega$ (left) and $\ell=0$ scanning $\mathrm{Re}\,\omega$ (right), where $\mathcal L_{\rm match}$ is flat and there is no valley.}
    \label{fig:landscape_shooting}
\end{figure*}

To address (ii) we repeat for the shooting ansatz the loss-landscape diagnostic of Sec. \ref{sec:method:failure}. One component of $\omega$ is frozen on a grid around its exact value (taken from the continued fraction, here used only as a diagnostic), the other component is held at its exact value, and only the weights of the two networks are trained for 500 Adam epochs; each point is the median over the last 50 steps, since Adam oscillates and a single step is noisy. Figure \ref{fig:landscape_shooting} shows the result for $\mu=0$. For $\ell=1$ (scanning $\omega_r$ and $\omega_i$) and for $\ell=2$ (scanning $\omega_r$) the matching loss has a valley in the neighborhood of the exact eigenvalue, in contrast with the monotonic behavior of the single-domain ansatz. In these cases $\mathcal L_{\rm match}$ drops by two to three and a half orders of magnitude, from the edges of the scanned range to the exact value (for $\ell=1$ from $\sim2\times10^{-6}$--$3\times10^{-6}$ to $2\times10^{-9}$ in $\omega_r$ and from $\sim2\times10^{-7}$--$5\times10^{-7}$ to $2\times10^{-9}$ in $\omega_i$; for $\ell=2$ from $\sim3\times10^{-5}$--$6\times10^{-5}$ to $2\times10^{-8}$), and $\mathcal L_{\rm eq}$ has its minimum in the same neighborhood ($2$--$3\times10^{-4}$). The $\ell=2$ curve shows one outlier in $\mathcal L_{\rm match}$ at $\omega_r\approx1.09$ ($\sim2\times10^{-4}$), probably a point where the short training did not converge, without affecting the valley. For $\ell=0$ the picture is different: over the whole range scanned, $\mathcal L_{\rm eq}$ varies by less than a factor of two and decreases monotonically with $\omega_r$, and $\mathcal L_{\rm match}$ is nearly flat, between $3\times10^{-9}$ and $9\times10^{-9}$, with no minimum at the exact value. In particular, for $\ell=0$ the matching loss at a wrong frequency is of the same order as it is at the eigenvalue for $\ell=1$ ($2\times10^{-9}$), so it does not single out the eigenvalue. We also tested an additional term that penalizes the variation of $G_H$ and $G_\infty$ far from $r_m$, where the exact solution has $G\approx\mathrm{const}$ for $\mu=0$. It did not cure $\ell=0$: for the weights explored it either left the matching loss monotonic or produced minima displaced from the exact value by several percent, i.e.\ it introduced a bias. This term is not used in the present work and is switched off in all results reported here.

\subsection{Scope and known limitation: overtone extraction} \label{sec:method:scope}

\begin{figure}[htbp]
    \centering
    \includegraphics[width=0.9\linewidth]{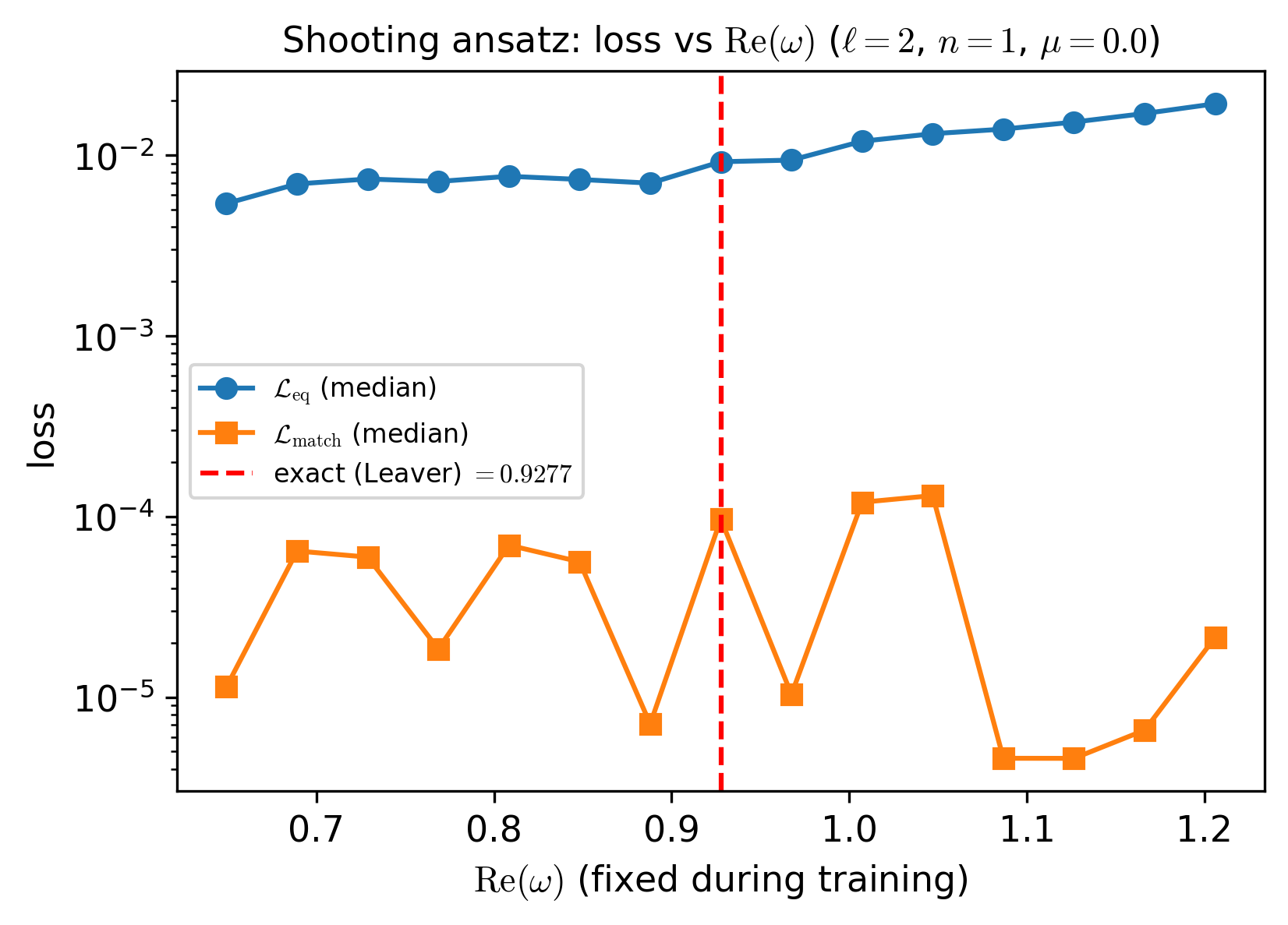}
    \caption{Loss landscape for the first overtone ($\ell=2$, $n=1$, $\mu=0$), scanning $\mathrm{Re}\,\omega$ with $\mathrm{Im}\,\omega$ fixed at the exact value. Dashed line: exact $\mathrm{Re}\,\omega$. The loss does not have a minimum at the eigenvalue.}
    \label{fig:landscape_overtone}
\end{figure}

This work validates the fundamental mode $n=0$. We attempted to extend the scheme to overtones in three ways: orthogonality (deflation) constraints against previously found modes with two different weightings, and, as a last attempt, WKB initialization with the appropriate $n$ and no orthogonality term. In all cases the optimization converged stably, with a matching loss between $5\times10^{-12}$ and $9\times10^{-9}$, but not to the physical overtone sequence (Table \ref{tab:overtones}). For $n=1$ and $n=3$ the frequency returns to the fundamental mode, $0.967-0.194\,i$ and $0.969-0.194\,i$ against $0.9673-0.1935\,i$ (differences below $0.2\%$), although the search was started from the WKB estimate of the corresponding overtone. For $n=2$ it ends at $0.918-0.799\,i$, a root that coincides with no mode of the exact spectrum. The result is from a single seed, and we use it only to show that the scheme does not reach the overtones. We interpret it as the matching condition being satisfied by the fundamental mode and by other complex roots, only one sequence of which, with the correct number of nodes of the eigenfunction, corresponds to the overtones, while the present loss carries no information to discriminate among them. The loss landscape for $\ell=2$, $n=1$ (Fig. \ref{fig:landscape_overtone}) supports this interpretation: with $\omega_i$ fixed at the exact overtone value, $\mathcal L_{\rm eq}$ stays between $5\times10^{-3}$ and $2\times10^{-2}$, with no minimum and about thirty times above the value at the $n=0$ eigenvalue ($3\times10^{-4}$), and $\mathcal L_{\rm match}$ is noisy, scattering by more than one order of magnitude ($5\times10^{-6}$--$1.3\times10^{-4}$) without any structure at the exact $\mathrm{Re}\,\omega$: the loss does not select the overtone.

\begin{table}[htbp]
\caption{Overtone attempt for $\ell=2$, $\mu=0$: shooting PINN initialized with the WKB estimate of each $n$, without orthogonality constraints (single seed), versus the exact continued-fraction values. For $n=1$ and $3$ the PINN returns the fundamental mode, $0.9673-0.1935\,i$.}
\label{tab:overtones}
\begin{ruledtabular}
\begin{tabular}{ccc}
$n$ & PINN & Leaver \\
\hline
1 & $0.967-0.194\,i$ & $0.928-0.591\,i$ \\
2 & $0.918-0.799\,i$ & $0.861-1.017\,i$ \\
3 & $0.969-0.194\,i$ & $0.788-1.476\,i$ \\
\end{tabular}
\end{ruledtabular}
\end{table}

Related limitations have been reported with other constructions. Cornell, Ncube and Harmsen \cite{Cornell2022}, for massless fields in asymptotically flat Schwarzschild and a compactified radial variable, obtained only fundamental modes: their loss includes regularization terms that penalize trivial eigenfunctions and favor the most energetic solutions, which are those with $n=0$, and the eigenvalue-scanning mechanism of Ref. \cite{Jin2022} was left as a possible route to overtones. Haddou \cite{Haddou2023} obtained overtones up to $n=7$ for near-extremal dRGT black holes, but in a case where the spectrum is given by an analytic P\"oschl--Teller-type formula and with training data that include exact values of the eigenfunction. Physics-informed operator learning has reached Kerr overtones up to n = 7 with relative errors of about $10^{-4}$ \cite{Gu2026}, but with a training set generated from Leaver's continued-fraction frequencies and with the overtone number as a network input. Whether overtones can be selected by a physics-only loss, without such supervision, remains open. We conclude that, for the present loss, extraction of overtones is not reliable and we rely on the continued-fraction method for $n>0$. Two further limitations apply: a sufficiently accurate initial frequency is needed, although convergence from initial values displaced by $20\%$ from the exact ones was observed, and for $\ell=0$ the loss does not select the eigenvalue.

\section{Results}
\label{sec:results}

In this section, all our results are for the fundamental mode $n=0$ of the massive scalar field in Schwarzschild spacetime, with $\mu\in\{0,\,0.1,\,0.3,\,0.5\}$ (that is, $M\mu\in\{0,\,0.05,\,0.15,\,0.25\}$). The reference values are the continued-fraction frequencies computed with multiple-precision arithmetic; the continued-fraction implementation reproduces the standard literature values for the massless field (for example $M\omega=0.4836-0.0968\,i$ for $\ell=2$ and $M\omega=0.2929-0.0977\,i$ for $\ell=1$). Errors are relative errors with respect to the continued fraction, $\delta\omega_r=|\omega_r-\omega_r^{\rm CF}|/|\omega_r^{\rm CF}|$, $\delta\omega_i$ defined likewise, and $\delta\omega=|\omega-\omega^{\rm CF}|/|\omega^{\rm CF}|$ for the complex frequency. For $\ell=1,2$ every PINN result is the mean and (population) standard deviation over five random seeds, in double precision, with the WKB initial guess and the training schedule of Sec. \ref{sec:method:training}; each training of one mode takes about 200\,s (median) on a laptop CPU (Intel Core i5-5350U, 1.8\,GHz, no GPU), against about $3$--$4$\,s for the continued fraction and between $0.06$ and $1.4$\,s for the first-order WKB estimate (single measurements, same machine; the larger WKB value includes the first call). The PINN is therefore roughly 50 to 60 times slower than the continued fraction for a single mode.

\subsection{Benchmark against the continued fraction method (Leaver)}
\label{sec:results:benchmark}

Table \ref{tab:main} compares the PINN with the continued fraction for $\ell=1,2$ over the whole range of $\mu$. For $\ell=2$ the PINN reproduces the exact frequency with a complex error of $0.06$--$0.09\%$ (mean over seeds; worst single run $0.19\%$), and the real part within $0.07\%$. For $\ell=1$ the complex error is $0.16$--$0.18\%$ for $\mu\le0.1$, $0.23\%$ at $\mu=0.3$ and $0.86\%$ at $\mu=0.5$; the real part is accurate to $0.08$--$0.45\%$, while the imaginary part is less accurate. Averaged over the four masses the complex error is $0.35\%$ for $\ell=1$ and $0.074\%$ for $\ell=2$, so that $\ell=1$ is the less accurate of the two multipoles, in particular at the largest mass. The worst single run of the whole $\ell=1,2$ set has a complex error of $1.1\%$ ($\ell=1$, $\mu=0.5$).

The PINN also improves substantially on the estimate that initializes it. The first-order WKB frequency has a complex error of $4.3$--$4.6\%$ for $\ell=2$ and $10$--$12\%$ for $\ell=1$, and training reduces these to the values above, i.e.\ by a factor of $50$--$76$ for $\ell=2$ and of $12$--$76$ for $\ell=1$ (the smallest factor at $\mu=0.5$). This is not a trivial reproduction of the initial condition, since no term of the loss refers to the WKB value.

\begin{table*}[htbp]
\caption{Fundamental mode ($n=0$): PINN versus the continued fraction (CF) for $\ell=1,2$ (units $2M=1$). PINN entries are the mean $\pm$ standard deviation (population) over five random seeds (double precision, WKB initial guess, L-BFGS up to 500 iterations).}
\label{tab:main}
\begin{ruledtabular}
\begin{tabular}{ccccc}
$\ell$ & $\mu$ & $\omega^{\rm CF}$ & $\mathrm{Re}\,\omega_{\rm PINN}$ & $\mathrm{Im}\,\omega_{\rm PINN}$ \\
\hline
1 & 0.0 & $0.5859-0.1953\,i$ & $0.5864\pm0.0003$ & $-0.1949\pm0.0007$ \\
1 & 0.1 & $0.5881-0.1940\,i$ & $0.5888\pm0.0006$ & $-0.1937\pm0.0007$ \\
1 & 0.3 & $0.6061-0.1830\,i$ & $0.6060\pm0.0005$ & $-0.1822\pm0.0013$ \\
1 & 0.5 & $0.6424-0.1601\,i$ & $0.6395\pm0.0010$ & $-0.1556\pm0.0019$ \\
\hline
2 & 0.0 & $0.9673-0.1935\,i$ & $0.9674\pm0.0006$ & $-0.1937\pm0.0003$ \\
2 & 0.1 & $0.9689-0.1930\,i$ & $0.9690\pm0.0005$ & $-0.1930\pm0.0004$ \\
2 & 0.3 & $0.9815-0.1886\,i$ & $0.9817\pm0.0008$ & $-0.1884\pm0.0006$ \\
2 & 0.5 & $1.0070-0.1798\,i$ & $1.0073\pm0.0008$ & $-0.1795\pm0.0003$ \\
\end{tabular}
\end{ruledtabular}
\end{table*}

\subsection{Systematic scan in $M\mu$}
\label{sec:results:scan}

\begin{figure*}[htbp]
    \centering
    \includegraphics[width=0.9\linewidth]{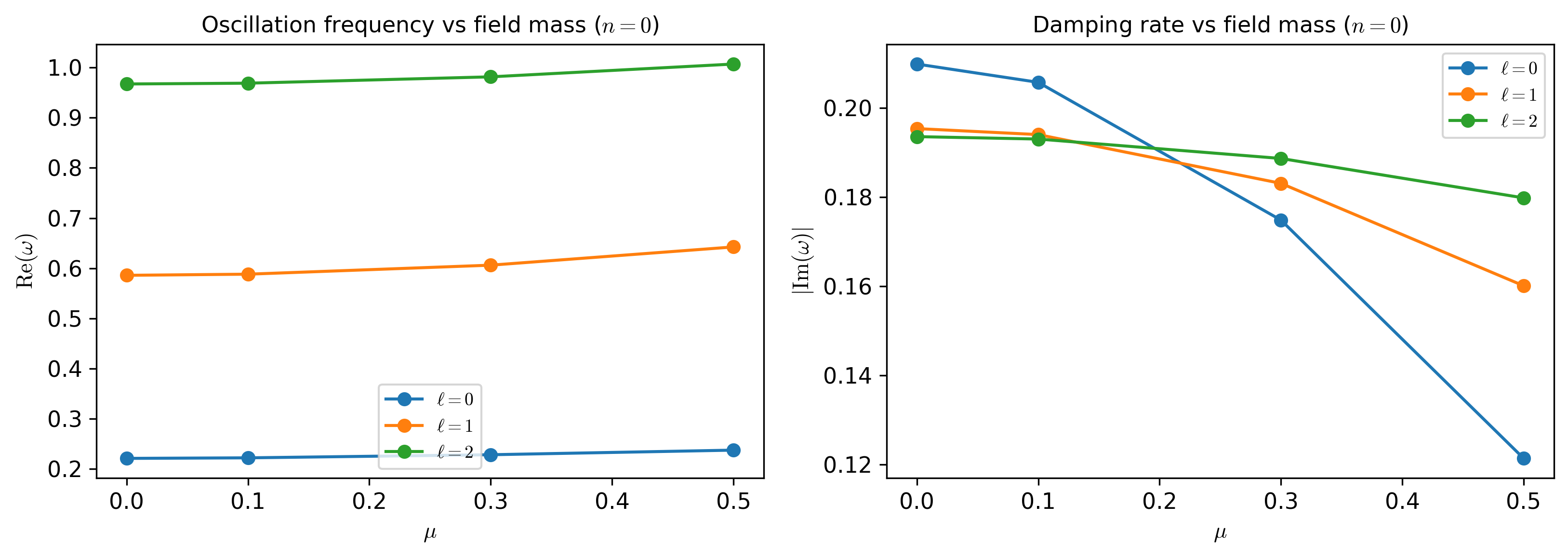}
    \caption{Real part (left) and damping rate (right) of the fundamental mode as a function of the field mass, from the continued fraction (units $2M=1$).}
    \label{fig:damping}
\end{figure*}

Increasing the field mass raises the real part and reduces the damping of the fundamental mode, an effect that is known for massive fields \cite{Konoplya2005} and that the continued fraction displays for all multipoles considered here (Fig. \ref{fig:damping}). Table \ref{tab:main} shows that the PINN follows this trend: for $\ell=2$, $\mathrm{Re}\,\omega$ grows from $0.9674\pm0.0006$ at $\mu=0$ to $1.0073\pm0.0008$ at $\mu=0.5$, against $0.9673$ and $1.0070$ for the exact values, and $|\mathrm{Im}\,\omega|$ decreases from $0.1937$ to $0.1795$, against $0.1935$ and $0.1798$. The method therefore resolves the dependence on $\mu$ without any information on it other than the potential.

\subsection{Error analysis: $\mathrm{Re}(\omega)$, $\mathrm{Im}(\omega)$, and complex $\omega$}
\label{sec:results:errors}

Table \ref{tab:errors} separates the errors. The real part is the more accurate component: its mean error is below $0.5\%$ in all cases and the largest single-run value is $0.66\%$. The imaginary part is less accurate, with a mean error of $0.14$--$0.26\%$ for $\ell=2$ and of $0.34$--$0.69\%$ for $\ell=1$ up to $\mu=0.3$, rising to $2.83\%$ at $\mu=0.5$. Standard deviations are population standard deviations over the five seeds.

\paragraph*{The role of the optimizer budget.} With the L-BFGS stage limited to $100$ iterations, the PINN underestimated $|\mathrm{Im}\,\omega|$ in all three seeds of the double-precision variant of Table \ref{tab:bias}, by $1.24\pm0.09\%$ for $\ell=1$, $\mu=0.1$, with a seed-to-seed scatter much smaller than the deviation. We investigated this bias (Table \ref{tab:bias}). The single-precision baseline ($L=8$, $1500$ Adam epochs) has an error in $\mathrm{Im}\,\omega$ of $2.4\pm1.0\%$ (individual seeds $1.1$--$3.5\%$). Each of three changes, the domain $L=10$, double precision, and $3000$ Adam epochs with $200$ L-BFGS iterations, lowers it to $1.2$--$1.4\%$, which is of the order of the seed-to-seed scatter of the baseline; only double precision also reduces this scatter, to $\pm0.09\%$. Combining the three gives $0.72\pm0.33\%$ and the combined variant still underestimates $|\mathrm{Im}\,\omega|$ in all three seeds. The decisive ingredient is the L-BFGS stage. PyTorch limits it to $1.25$ times the maximum number of iterations in function evaluations, so that with $100$ iterations requested it ended after $62$--$63$ iterations ($125$ evaluations); switching off the gradient and loss-change tolerances changed nothing. Allowing $500$ iterations (the stage then ends on its stopping criteria, after $100$--$320$ iterations) lowers the error in $\mathrm{Im}\,\omega$ from $1.24\pm0.09\%$ to $0.36\pm0.17\%$ and the complex error from $0.46\%$ to $0.15\%$ (the same three seeds, double precision). If the tolerances are also switched off, the stage runs until the evaluation limit ($313$--$328$ iterations for $500$ requested) and the error in $\mathrm{Im}\,\omega$ is $0.26\pm0.19\%$ (complex error $0.15\%$), slightly lower in each seed than with the tolerances but of the same size; with $2000$ iterations requested ($1122$--$1636$ iterations used) it is $0.25\pm0.20\%$, so the benefit saturates. All results of this work use the budget of $500$ iterations with the default tolerances.

With this budget the systematic underestimate is gone for $\ell=2$: the error in $\mathrm{Im}\,\omega$ is $0.14$--$0.26\%$ and $|\mathrm{Im}\,\omega|$ is underestimated in $10$ of $20$ runs. For $\ell=1$ the picture depends on $\mu$. For $\mu\le0.3$ the sign is mixed ($|\mathrm{Im}\,\omega|$ is underestimated in $3$ of $5$ runs at each mass) and the error, $0.3$--$0.7\%$, is of the size of the seed-to-seed scatter. At $\mu=0.5$, however, $|\mathrm{Im}\,\omega|$ is underestimated in all five runs, by $2.8\%$ on average, and the scatter is smaller than the deviation ($\mathrm{Im}\,\omega=-0.1556\pm0.0019$ against $-0.1601$). For $\ell=1$ at the largest mass the error in $\mathrm{Im}\,\omega$ is therefore a systematic effect and not statistical noise, and the standard deviations of the tables should not be read as error bars on the accuracy. We have not identified the origin of this residual; the variants of Table \ref{tab:bias} were tested only at $\mu=0.1$, where no systematic bias is left with the schedule of this study. A possible cause is the logarithmic phase $r^{iM\mu^2/q}$ of the outgoing solution, which is not included in the ansatz of Eq.~\eqref{eq:psiinf} and must be learned by $G_\infty$; its effect grows with $\mu$, and including it in the prefactor is a natural test for future work.

\begin{table*}[htbp]
\caption{Relative errors (\%) of the PINN with respect to the continued fraction (mean $\pm$ population standard deviation over five seeds; L-BFGS up to 500 iterations), the largest complex error among the five seeds, and the complex error of the first-order WKB initial guess.}
\label{tab:errors}
\begin{ruledtabular}
\begin{tabular}{ccccccc}
$\ell$ & $\mu$ & $\delta\omega_r$ & $\delta\omega_i$ & $\delta\omega$ & worst $\delta\omega$ & WKB $\delta\omega$ \\
\hline
1 & 0.0 & $0.09\pm0.05$ & $0.35\pm0.19$ & $0.16\pm0.05$ & 0.23 & 11.8 \\
1 & 0.1 & $0.12\pm0.11$ & $0.34\pm0.15$ & $0.18\pm0.07$ & 0.30 & 11.8 \\
1 & 0.3 & $0.08\pm0.04$ & $0.69\pm0.53$ & $0.23\pm0.14$ & 0.48 & 11.2 \\
1 & 0.5 & $0.45\pm0.15$ & $2.83\pm1.17$ & $0.86\pm0.16$ & 1.06 & 10.4 \\
\hline
2 & 0.0 & $0.04\pm0.04$ & $0.14\pm0.10$ & $0.06\pm0.03$ & 0.12 & 4.6 \\
2 & 0.1 & $0.04\pm0.04$ & $0.16\pm0.10$ & $0.06\pm0.03$ & 0.11 & 4.6 \\
2 & 0.3 & $0.07\pm0.05$ & $0.26\pm0.17$ & $0.09\pm0.05$ & 0.19 & 4.5 \\
2 & 0.5 & $0.07\pm0.05$ & $0.20\pm0.10$ & $0.08\pm0.04$ & 0.16 & 4.3 \\
\end{tabular}
\end{ruledtabular}
\end{table*}

\begin{table}[htbp]
\caption{Bias test for $\ell=1$, $\mu=0.1$ (three seeds per variant): relative error in $\mathrm{Im}\,\omega$ and in the complex frequency (\%) as the precision, domain size $L$, training length and L-BFGS budget are varied. The baseline is single precision, $L=8$, 1500 Adam epochs and L-BFGS limited to 100 iterations (200 for the 3000-epoch variants); in all but the last row the L-BFGS stage was stopped by the limit of function evaluations, after about 62 iterations (about 125 for the variants with 200 iterations requested). The last row has the standard schedule of this study, in double precision with L-BFGS up to 500 iterations.}
\label{tab:bias}
\begin{ruledtabular}
\begin{tabular}{lcc}
variant & $\delta\omega_i$ & $\delta\omega$ \\
\hline
baseline & $2.40\pm1.01$ & $0.79\pm0.32$ \\
$L=10$ & $1.40\pm0.68$ & $0.47\pm0.20$ \\
3000 epochs & $1.19\pm0.91$ & $0.46\pm0.26$ \\
double precision & $1.24\pm0.09$ & $0.46\pm0.03$ \\
double, $L=10$, 3000 epochs & $0.72\pm0.33$ & $0.28\pm0.05$ \\
double, L-BFGS 500 it & $0.36\pm0.17$ & $0.15\pm0.05$ \\
\end{tabular}
\end{ruledtabular}
\end{table}

\paragraph*{Dependence on the initial frequency.} Starting from the WKB estimate leaves open whether the result depends on it. We therefore repeated the training for $\ell=1,2$ and $\mu=0,\,0.3$ starting from $\omega_r$ and $\omega_i$ displaced by $\pm20\%$ from the exact values (four combinations, double precision, the standard schedule, one seed). All 16 runs converged to the fundamental mode, with complex errors between $0.04\%$ and $0.60\%$. For $\ell=2$ the errors ($0.04$--$0.09\%$) are the same as those obtained from the WKB guess with this seed ($0.06\%$ and $0.08\%$). For $\ell=1$ they are somewhat larger: $0.26$--$0.53\%$ at $\mu=0$ and $0.22$--$0.60\%$ at $\mu=0.3$, against $0.23\%$ and $0.26\%$ from the WKB guess, and the larger values occur when the initial $\omega_r$ is displaced downward, by $-20\%$ (the four runs with $\delta\omega>0.35\%$ all have this property). The basin of attraction therefore contains at least this neighborhood of the exact value, which includes the WKB estimates (whose errors reach $12\%$ for $\ell=1$), although for $\ell=1$ the final accuracy depends weakly on the starting point. The test was not repeated for the other values of $\mu$.

\begin{figure}[htbp]
    \centering
    \includegraphics[width=0.95\linewidth]{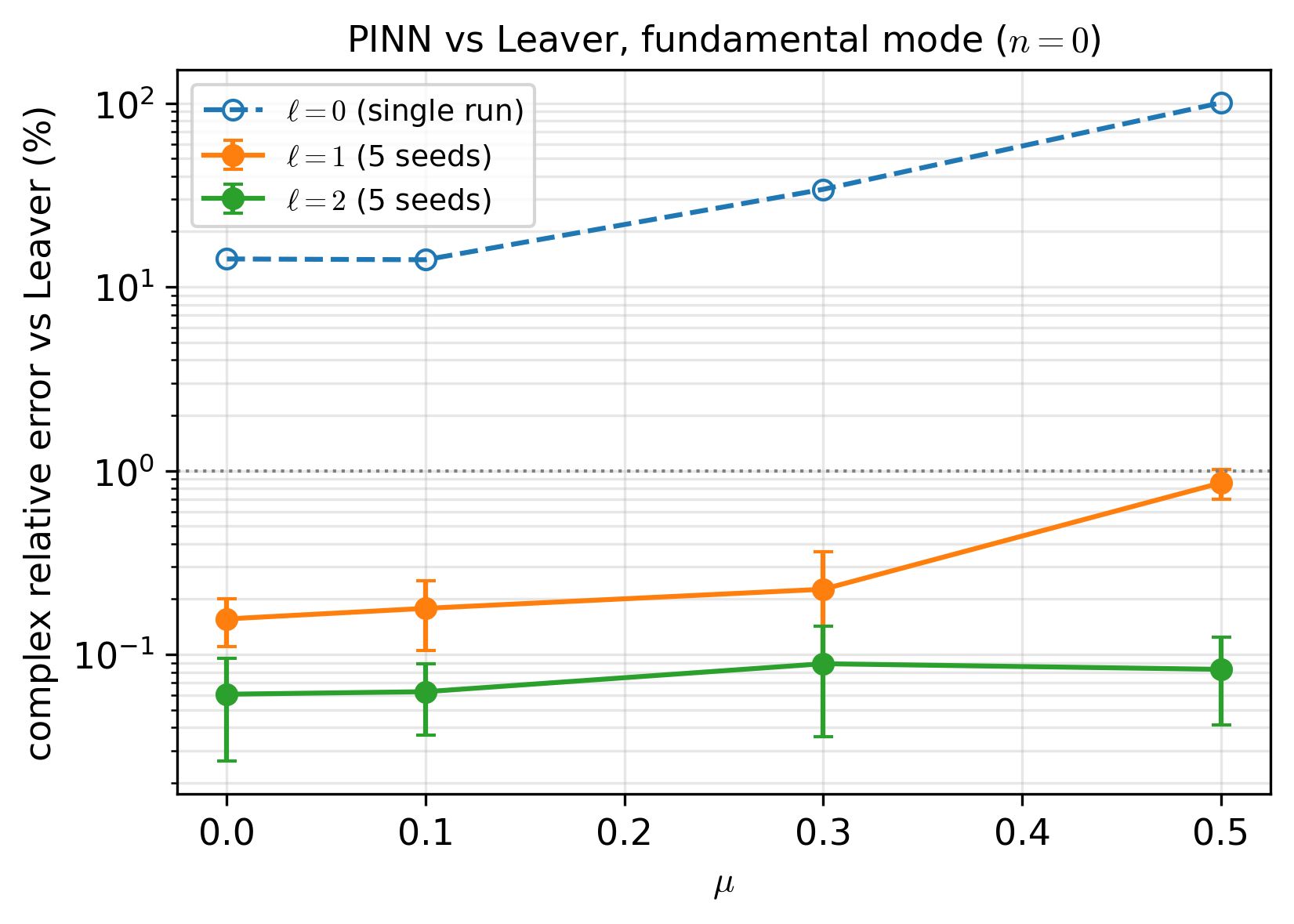}
    \caption{Complex relative error of the PINN with respect to the continued fraction as a function of $\mu$ (logarithmic scale). For $\ell=1,2$, markers and error bars are the mean and standard deviation over five seeds (double precision, L-BFGS up to 500 iterations), as in Table \ref{tab:errors}; for $\ell=0$ (hollow markers) a single run is shown, outside the validity range of the method. Dotted line: $1\%$.}
    \label{fig:error_mu}
\end{figure}

The errors as a function of $\mu$ and $\ell$ are summarized in Fig. \ref{fig:error_mu}, which also shows the $\ell=0$ case.

\subsection{Effect of the frequency error on the ringdown waveform}
\label{sec:results:ringdown}

\begin{figure*}[htbp]
    \centering
    \includegraphics[width=0.95\linewidth]{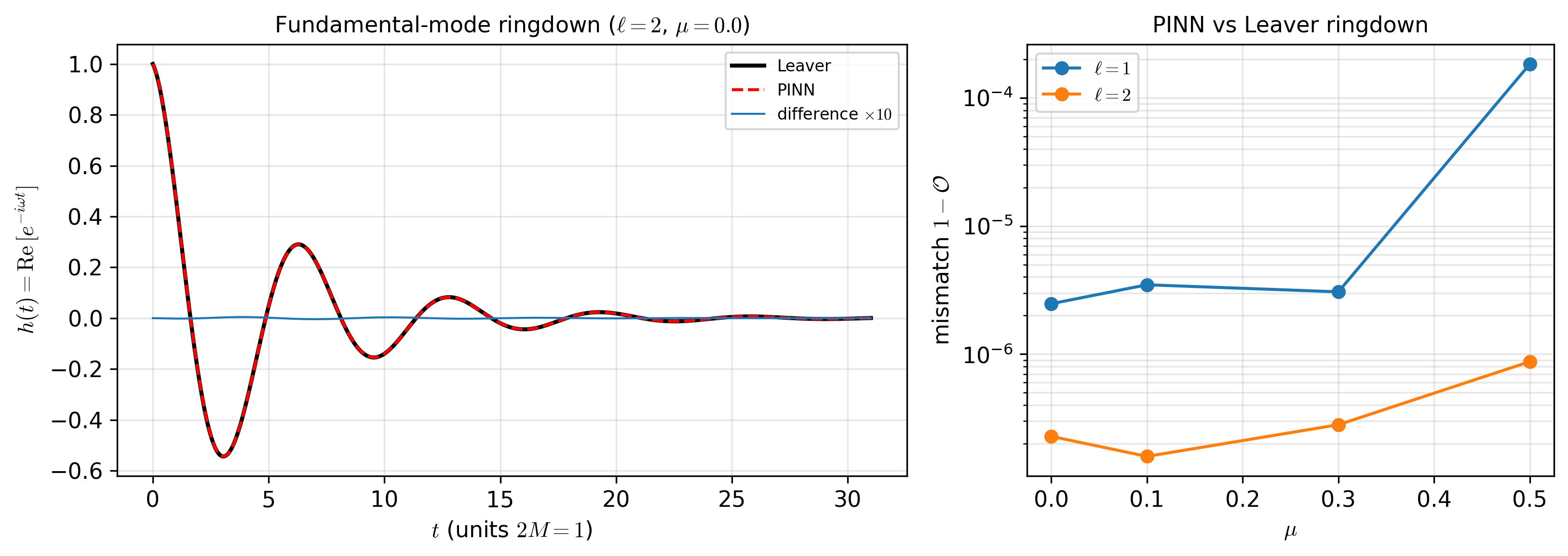}
    \caption{Single-mode ringdown $h(t)=\mathrm{Re}\,[e^{-i\omega t}]$ of the fundamental mode, built from the PINN and from the continued-fraction frequency (units $2M=1$). Left: $\ell=2$, $\mu=0$; the thin line is the difference multiplied by $10$. Right: mismatch between the two signals as a function of $\mu$ for $\ell=1,2$ (seed-mean PINN frequencies, no maximization over phase, amplitude or time shift).}
    \label{fig:ringdown}
\end{figure*}

The percent-level errors of Table \ref{tab:errors} are easier to interpret through the time-domain signal they imply. At late times a perturbation of the black hole is dominated by the fundamental mode, $h(t)=\mathrm{Re}\,[A\,e^{-i\omega t}]$, and we compare the signal built with the PINN frequency with the one built with the continued-fraction frequency, taking the same amplitude and phase at $t=0$ (Fig. \ref{fig:ringdown}). The comparison is restricted to the single mode $n=0$, which is what the method provides, and uses the seed-mean frequencies of Table \ref{tab:main}.

We quantify the difference with three numbers (Table \ref{tab:ringdown}). The first is the decay time $\tau=1/|\mathrm{Im}\,\omega|$; since $\mathrm{Re}\,\omega$ is accurate, the relative error of $\tau$ is essentially the error of $|\mathrm{Im}\,\omega|$, with the opposite sign: where $|\mathrm{Im}\,\omega|$ is underestimated, the PINN signal decays slightly more slowly. The second is the phase accumulated between the two signals up to $t=\tau_{\rm CF}$, $\Delta\varphi=(\mathrm{Re}\,\omega_{\rm PINN}-\mathrm{Re}\,\omega_{\rm CF})\,\tau_{\rm CF}$. The third is the mismatch $1-\mathcal O$, with
\begin{equation}
\mathcal O=\frac{\langle h_1,h_2\rangle}{\sqrt{\langle h_1,h_1\rangle\langle h_2,h_2\rangle}},\qquad \langle a,b\rangle=\int_0^{T}a(t)\,b(t)\,dt,
\end{equation}
where $T=25\,\tau_{\rm CF}$ is long enough for the integral to converge. We do not maximize over amplitude, phase or time shift, so the values quoted are upper bounds of the maximized mismatch usually employed in gravitational-wave data analysis.

For $\ell=2$ the decay time differs by at most $0.2\%$ (with either sign), the accumulated phase is below $2\times10^{-3}$\,rad, and the mismatch is between $2\times10^{-7}$ and $9\times10^{-7}$. For $\ell=1$ the decay time is overestimated by $0.2$--$0.5\%$ for $\mu\le0.3$ and by $2.9\%$ for $\mu=0.5$, the accumulated phase is below $4\times10^{-3}$\,rad for $\mu\le0.3$ and $0.018$\,rad for $\mu=0.5$, and the mismatch is $2.5\times10^{-6}$ to $3.5\times10^{-6}$ for $\mu\le0.3$, rising to $1.8\times10^{-4}$ at $\mu=0.5$. The signal is dominated by the amplitude of the first oscillations, which depends little on a small error in the damping, so the mismatch is much smaller than the relative error of $\mathrm{Im}\,\omega$. The errors of the PINN are therefore small for the single-mode waveform; they would matter only for an analysis precise enough to resolve a difference of a few per cent in the damping time of $\ell=1$ at large mass. This comparison is noise-free and contains only the fundamental mode, so it does not replace a study of the sensitivity of a realistic ringdown analysis, which would also need the overtones that the present method does not provide.

\begin{table}[htbp]
\caption{Ringdown comparison between the PINN (seed-mean frequency) and the continued fraction (units $2M=1$): decay time $\tau=1/|\mathrm{Im}\,\omega|$ of the continued fraction, relative error of $\tau$ for the PINN, and mismatch.}
\label{tab:ringdown}
\begin{ruledtabular}
\begin{tabular}{ccccc}
$\ell$ & $\mu$ & $\tau_{\rm CF}$ & $\delta\tau$ (\%) & $1-\mathcal O$ \\
\hline
1 & 0.0 & 5.12 & $+0.2$ & $2.5\times10^{-6}$ \\
1 & 0.1 & 5.16 & $+0.2$ & $3.5\times10^{-6}$ \\
1 & 0.3 & 5.46 & $+0.5$ & $3.1\times10^{-6}$ \\
1 & 0.5 & 6.25 & $+2.9$ & $1.8\times10^{-4}$ \\
\hline
2 & 0.0 & 5.17 & $-0.1$ & $2.3\times10^{-7}$ \\
2 & 0.1 & 5.18 & $0.0$ & $1.6\times10^{-7}$ \\
2 & 0.3 & 5.30 & $+0.1$ & $2.8\times10^{-7}$ \\
2 & 0.5 & 5.56 & $+0.2$ & $8.7\times10^{-7}$ \\
\end{tabular}
\end{ruledtabular}
\end{table}

\subsection{Differential equation residual and matching error}
\label{sec:results:residual}

\begin{figure}[htbp]
    \centering
    \includegraphics[width=0.95\linewidth]{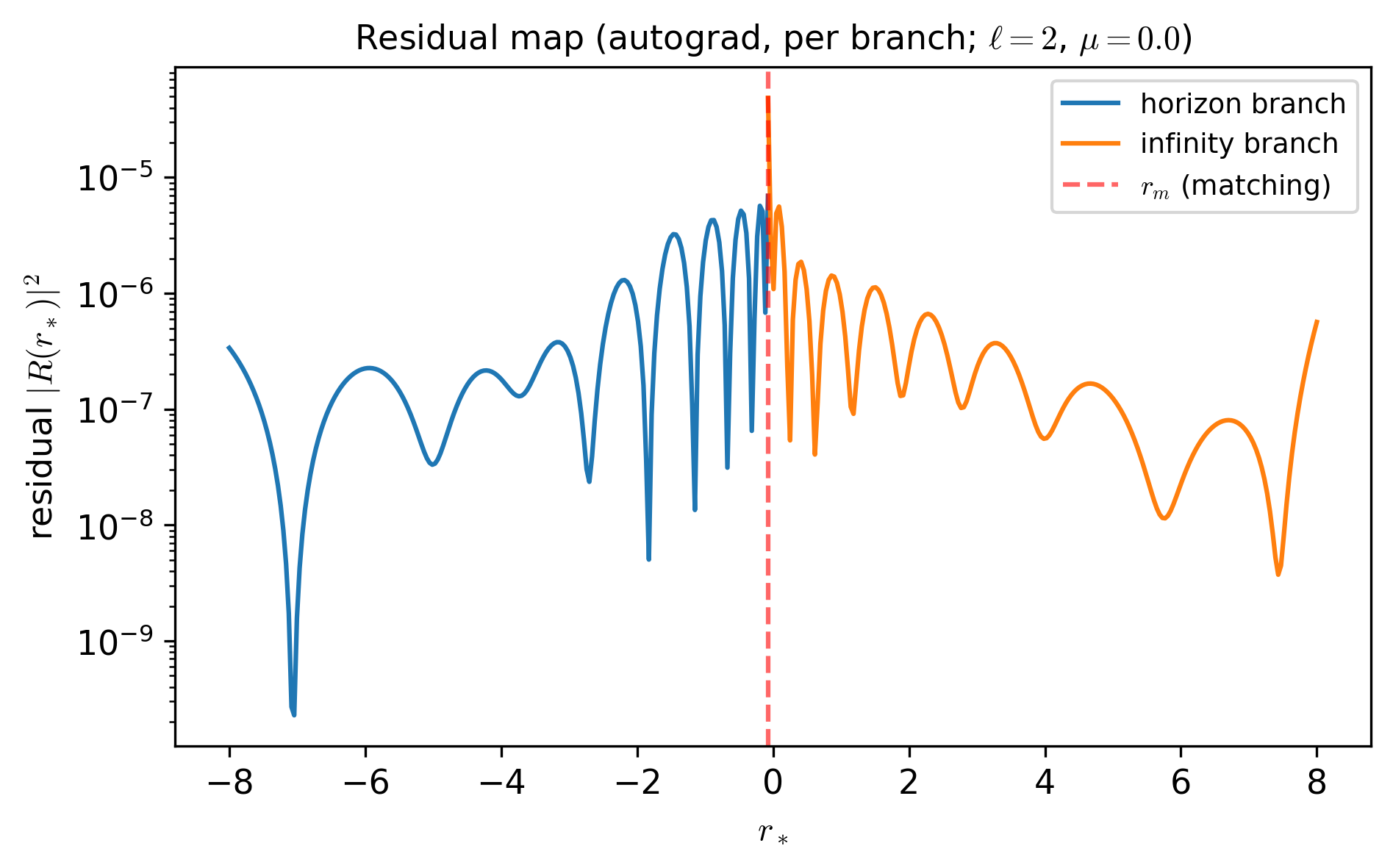}
    \caption{Squared residual of the wave equation along $r_*$ for the converged mode ($\ell=2$, $\mu=0$), computed by automatic differentiation separately on the horizon and infinity branches. The dashed line marks the matching point $r_m$.}
    \label{fig:residual}
\end{figure}

\begin{figure}[htbp]
    \centering
    \includegraphics[width=0.95\linewidth]{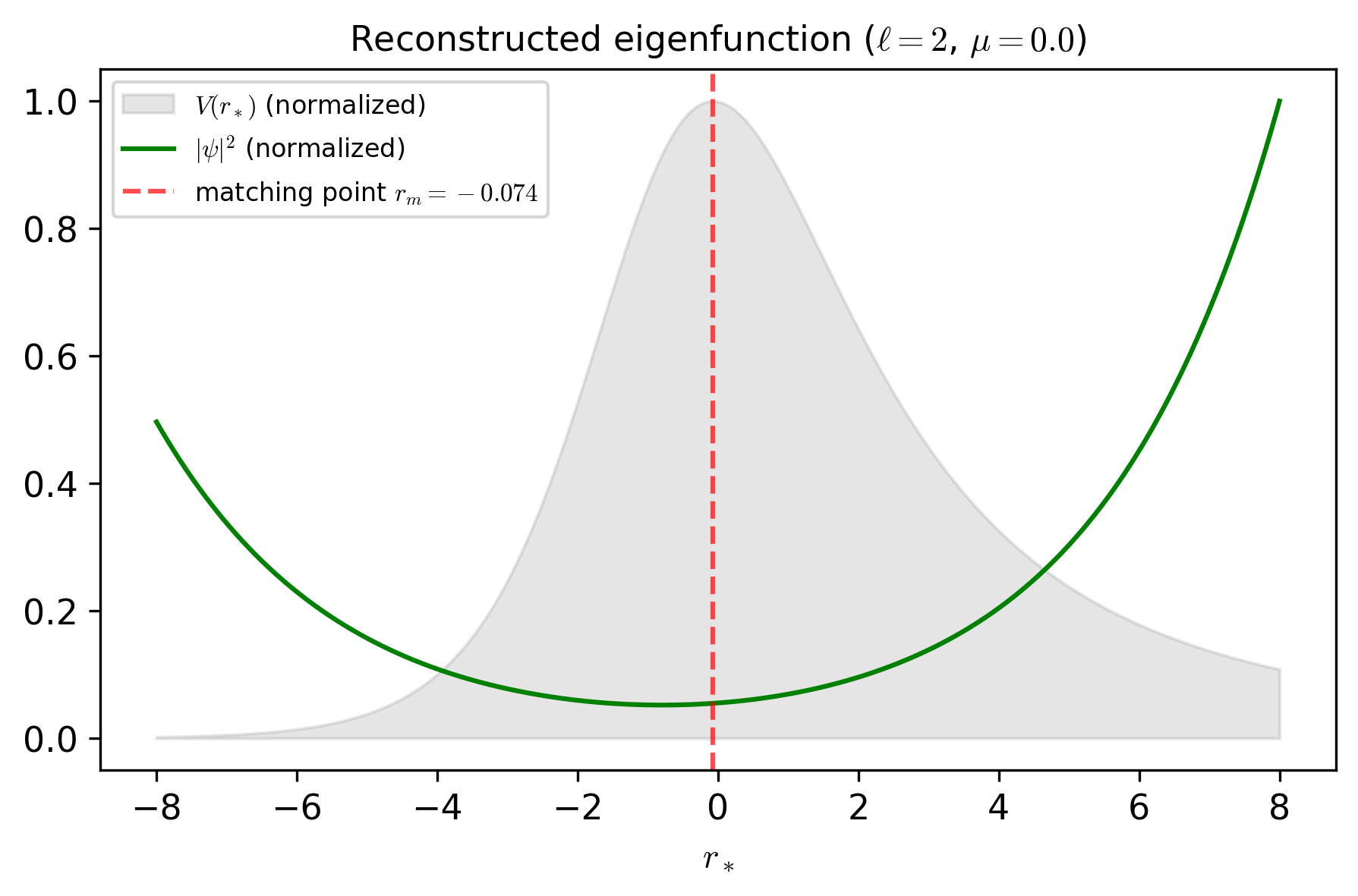}
    \caption{Reconstructed eigenfunction $|\psi|^2$ (normalized) for $\ell=2$, $\mu=0$, overlaid on the normalized effective potential. The dashed line marks the matching point $r_m$.}
    \label{fig:eigenfunction}
\end{figure}

Figure \ref{fig:residual} shows the squared residual $|\mathcal R|^2$ of the wave equation for the converged mode ($\ell=2$, $\mu=0$), evaluated by automatic differentiation on a dense grid separately on each branch. It oscillates, following the structure of the eigenfunction, between $\sim10^{-8}$ and $\sim10^{-6}$ away from the peak, rises to a few $10^{-6}$ within about two units of $r_*$ of $r_m$, reaches only $3\times10^{-7}$ and $6\times10^{-7}$ at the horizon-side and infinity-side edges of the domain, and has its largest value, about $5\times10^{-5}$, in a very narrow spike at $r_m$, where the normalization and matching conditions act. The maps for $\ell=1$ and $\ell=0$ have the same structure and order of magnitude, with edge values of up to a few $10^{-6}$. The reconstructed eigenfunction (Fig. \ref{fig:eigenfunction}) has a smooth minimum near $r_*\simeq-0.8$ and grows toward both ends, as required for a quasinormal mode; within the resolution of the figure it shows no discontinuity or kink at $r_m$, where the two branches are joined, and the same holds for $\ell=1$ and $\ell=0$.

Two caveats are in order. First, a small residual and a small matching loss do not certify the eigenvalue. For $\ell=0$ the residual map has the same magnitude as for $\ell=1,2$, and $\mathcal L_{\rm match}$ reaches values as low as $\sim10^{-12}$ (Fig. \ref{fig:conv_l0}), yet the frequency is off by more than $10\%$. The networks are flexible enough to satisfy the equation on both sides, and the matching of the derivatives at $r_m$, for a frequency that is not an eigenvalue; this is the failure mode (ii) of Sec.~\ref{sec:method:landscape}, since the regularity of $G_H$ and $G_\infty$ is not enforced. The accuracy of the method is therefore established by the comparison with the continued fraction, not by the residual. Second, the continuity of $\psi$ at $r_m$ is imposed only through the normalization of each branch; we therefore evaluate the mismatch $|\psi_H(r_m)-\psi_\infty(r_m)|$ a posteriori. For $\mu=0$ (seed $0$) it is $9.0\times10^{-6}$ for $\ell=1$ (with $\mathcal L_{\rm match}=1.3\times10^{-11}$) and $7.1\times10^{-6}$ for $\ell=2$ ($\mathcal L_{\rm match}=9.5\times10^{-13}$), i.e.\ continuity holds to well below the percent level. It holds equally for the failed $\ell=0$ case, where the mismatch is $1.7\times10^{-5}$ ($\mathcal L_{\rm match}=1.9\times10^{-11}$) after 1500 epochs and $3.4\times10^{-6}$ ($4.0\times10^{-12}$) after 6000; continuity and matching are thus satisfied for a frequency that is not an eigenvalue, which reinforces the first caveat.

\subsection{Stability, convergence, and the $\ell=0$ case}
\label{sec:results:stability}

The method does not work for $\ell=0$. Table \ref{tab:l0} shows that the PINN converges to a frequency that is $14\%$ off for $\mu=0$ and for $\mu=0.1$, and that the error is larger for larger masses ($34\%$ at $0.3$; at $0.5$ the PINN does not find a damped mode). We identify three separate causes, which are not equally well understood.

(i) For $\ell=0$ the loss does not single out the eigenvalue even for $\mu=0$: the landscape of Fig. \ref{fig:landscape_shooting} (bottom right) has no minimum at the exact value, which is a property of the loss and not of the optimization. This is the dominant limitation and it is present at all $\mu$.

(ii) The first-order WKB estimate, used as the initial condition, is far from the exact value for $\ell=0$ (complex error $52$--$59\%$ for $\mu\le0.3$), so the optimization starts far from the eigenvalue.

(iii) For $\mu=0.3$ and $0.5$ the exact real part is smaller than the field mass ($\omega_r=0.228<0.3$ and $0.237<0.5$), the regime in which, as discussed in Sec. \ref{sec:framework:bc}, the principal branch of $q$ selects a growing solution and the mode is defined by analytic continuation. For $\mu=0.5$ the situation is more severe: the effective potential has no local maximum at all (it increases monotonically toward $\mu^2$), so that the barrier on which both the WKB estimate and the matching point $r_m$ are built does not exist. The WKB frequency collapses to $\omega_r\approx\mu$ with $\mathrm{Im}\,\omega\approx0$, and the PINN, started there, converges to $\mathrm{Im}\,\omega\approx0$ (Table~\ref{tab:l0}). This is a regime to which the construction does not apply.

\begin{figure*}[htbp]
    \centering
    \includegraphics[width=0.9\linewidth]{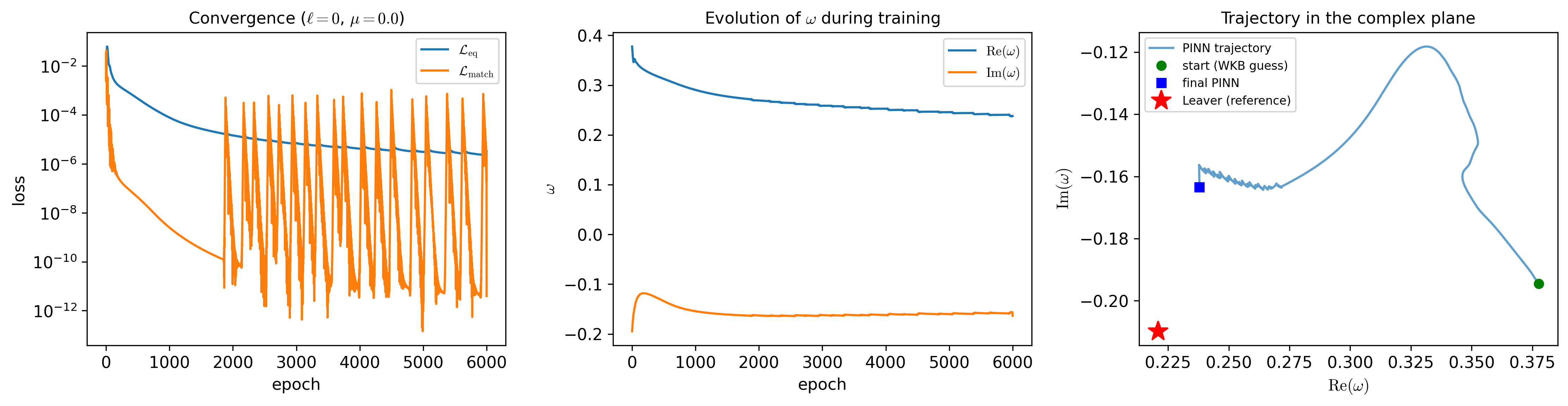}
    \caption{Training history for $\ell=0$, $\mu=0$, with $6000$ Adam epochs followed by L-BFGS: losses (left), evolution of $\omega$ (center), and trajectory in the complex plane (right) compared with the continued fraction (star). The frequency drifts away from the WKB guess without settling at the exact value (final $\omega=0.2379-0.1634\,i$), while $\mathcal L_{\rm eq}$ decreases slowly; $\mathcal L_{\rm match}$ reaches very small values but shows recurrent transient increases of up to $10^{-4}$--$10^{-3}$.}
    \label{fig:conv_l0}
\end{figure*}

Longer training does not cure the problem. In a run of $6000$ Adam epochs for $\mu=0$ (seed $0$, Fig. \ref{fig:conv_l0}) $\mathrm{Re}\,\omega$ keeps drifting downward, from $0.2772$ at epoch $1500$ to $0.2402$ at epoch $5700$, with $\mathcal L_{\rm eq}$ still decreasing, while $\mathrm{Im}\,\omega$ stays near $-0.16$. The final value, after the L-BFGS stage, is $\omega=0.2379-0.1634\,i$, against $0.2209-0.2098\,i$ for the continued fraction: $\mathrm{Re}\,\omega$ is $7.7\%$ too large, $|\mathrm{Im}\,\omega|$ is $22\%$ too small, and the complex error is $16.2\%$. This is larger than the $14.2\%$ of the standard schedule (Table \ref{tab:l0}), because the real part approaches the exact value while the imaginary part moves away from it. The endpoint thus depends on the training length, while the losses reach $\mathcal L_{\rm match}\sim10^{-12}$--$10^{-11}$; this is what one expects when the loss has no stationary point at the eigenvalue, and longer training does not improve the estimate.

We regard $\ell=0$ as outside the validity range of the present method. The cases $\ell\ge1$ do not suffer from these problems: the potential has a barrier for all the masses considered, and the exact real part exceeds the mass.

\begin{table}[htbp]
\caption{The case $\ell=0$ (single runs with seed $0$, double precision, standard schedule of 1500 Adam epochs followed by L-BFGS with up to 500 iterations): PINN versus the continued fraction, and complex relative errors (\%) of the PINN and of the first-order WKB estimate. For $\mu=0.5$ the potential has no local maximum.}
\label{tab:l0}
\begin{ruledtabular}
\begin{tabular}{ccccc}
$\mu$ & $\omega^{\rm CF}$ & $\omega_{\rm PINN}$ & $\delta\omega_{\rm PINN}$ & $\delta\omega_{\rm WKB}$ \\
\hline
0.0 & $0.2209-0.2098\,i$ & $0.2473-0.1755\,i$ & 14.2 & 52.3 \\
0.1 & $0.2220-0.2057\,i$ & $0.2486-0.1725\,i$ & 14.1 & 52.9 \\
0.3 & $0.2282-0.1748\,i$ & $0.3115-0.1239\,i$ & 34.0 & 59.4 \\
0.5 & $0.2373-0.1214\,i$ & $0.4759-3\times10^{-10}\,i$ & 100.4 & 108.1 \\
\end{tabular}
\end{ruledtabular}
\end{table}

\begin{figure*}[htbp]
    \centering
    \includegraphics[width=0.9\linewidth]{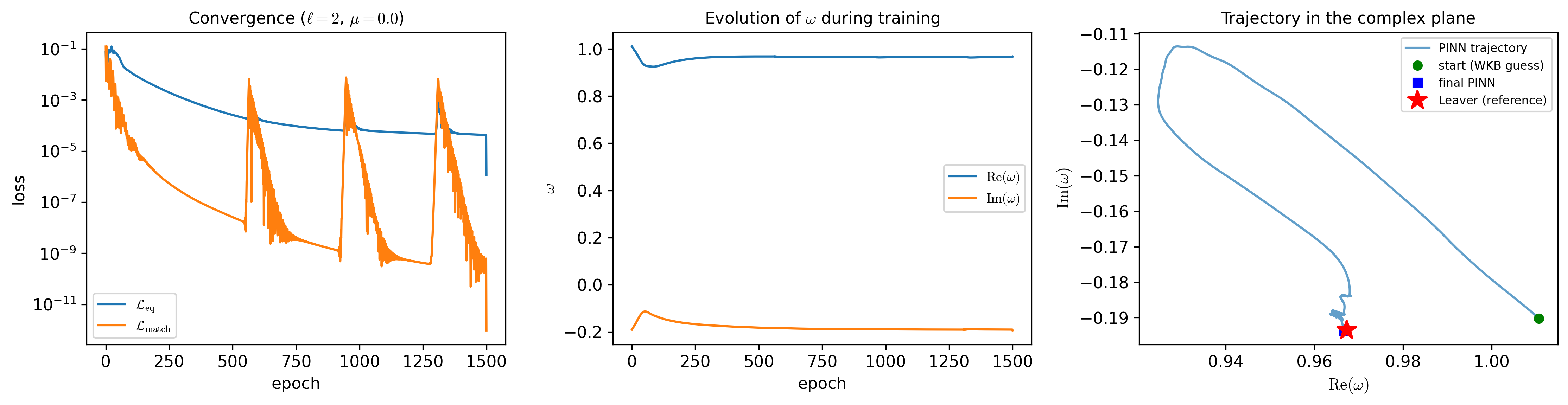}
    \caption{Training history for $\ell=2$, $\mu=0$ (1500 Adam epochs followed by L-BFGS), same panels as in Fig. \ref{fig:conv_l0}. After an excursion in the complex plane the frequency converges to the neighborhood of the exact value. $\mathcal L_{\rm match}$ falls to $\lesssim10^{-8}$ between transient increases of up to $10^{-3}$--$10^{-2}$, which do not prevent the convergence of $\omega$.}
    \label{fig:conv_l2}
\end{figure*}

\section{Conclusion}
\label{sec:conclusion}

We have presented a shooting-type physics-informed neural network for the fundamental quasinormal mode of a massive scalar field in Schwarzschild spacetime. The eigenfunction is represented on each side of the potential peak by a neural-network correction multiplying the exact asymptotic factor of the corresponding boundary condition, the complex frequency is a trainable parameter, and the two branches are joined by a matching condition equivalent to the vanishing of the Wronskian. No term of the loss uses a known frequency; the only external input is a first-order WKB estimate used as initial value.

For $\ell=1,2$ and $\mu=0$--$0.5$ ($M\mu\le0.25$) the PINN reproduces the continued-fraction frequencies with a mean complex error (five seeds) of $0.06$--$0.09\%$ for $\ell=2$ and $0.16$--$0.86\%$ for $\ell=1$, improving the WKB initial guess by a factor between $12$ and $76$, and it converges from initial frequencies displaced by $20\%$ from the exact values. The real part is accurate to better than $0.5\%$. A bias that made $|\mathrm{Im}\,\omega|$ too small in all runs of a first study with a short optimizer budget is, for the most part, an artifact of premature termination of the L-BFGS stage, and disappears for $\ell=2$ with the budget used here; for $\ell=1$ a residual underestimate remains only at the largest mass, of $2.8\%$ at $M\mu=0.25$, whose origin is open; a candidate is the logarithmic phase of the outgoing solution, which the ansatz does not include.

The diagnostic of the loss landscape explains why a single-domain ansatz cannot single out the eigenvalue, and why the shooting ansatz can for $\ell=1,2$. The same diagnostic marks the limits of the method. For $\ell=0$ the loss has no minimum at the eigenvalue, and for $\mu=0.5$ the effective potential has no barrier, so the construction does not apply; for overtones the search returns the fundamental mode or a spurious root of the matching condition, which the loss cannot discriminate. We therefore do not claim results for $\ell=0$ or for $n>0$; the continued-fraction method remains the appropriate tool for these cases. The PINN is also slower than the classical methods (about $200$\,s per mode against about $3$\,s for the continued fraction, on the same laptop CPU), so it is not a replacement for them where they apply.

The potential interest of the approach lies elsewhere: it depends only on the effective potential and on the asymptotic form of the boundary conditions, and the implementation requires only a potential built from a generic static, spherically symmetric metric, so it can be used on geometries for which neither a continued-fraction expansion nor a reliable WKB estimate is available. Natural continuations are overtones, for which a different formulation of the eigenvalue problem will be needed, the application to such metrics, and the treatment of rotating black holes, which requires a separate architecture.

\begin{acknowledgments}
\noindent M. B. Cruz acknowledges financial support from the Conselho Nacional de Desenvolvimento Cient\'{i}fico e Tecnol\'{o}gico (CNPq), through grant 301812/2026-8.
\end{acknowledgments}

\bibliography{references}

\end{document}